\documentclass[11pt]{article}
\usepackage{fullpage}
\usepackage[T1]{fontenc}
\usepackage{lmodern,amsmath,amssymb,amsthm,mathtools,microtype}
\usepackage[hidelinks,bookmarks=false]{hyperref}

\newtheorem{theorem}{Theorem}
\newtheorem{lemma}{Lemma}[section]

\newcommand{\E}{\mathbb E}
\newcommand{\R}{\mathbb R}
\newcommand{\zero}{\mathbf{0}}
\newcommand{\one}{\mathbf{1}}

\newcommand{\ip}[2]{\langle #1,#2\rangle}
\newcommand{\heading}[1]{\par\medskip\noindent\textbf{#1}\enspace\ignorespaces}
\newcommand{\xx}{\mathsf{x}}
\newcommand{\yy}{\mathsf{y}}
\newcommand{\X}{\mathcal X}
\newcommand{\diag}{\operatorname{diag}}
\newcommand{\signs}{\{-1,1\}}
\newcommand{\Var}{\operatorname{Var}}
\newcommand{\tran}{^{\mathsf T}}
\newcommand{\op}{\mathrm{op}}
\newcommand{\subhead}[1]{\subsection*{#1}}
\newcommand{\ee}{\mathbf e}
\newcommand{\obj}{\widetilde H}

\numberwithin{equation}{section}
\allowdisplaybreaks[1]

\begin{document}

\title{Unconstrained Submodular Maximization in a Constant Expected Number of Query Rounds}

\author{
  Alina Ene\thanks{Department of Computer Science, Boston University, \texttt{aene@bu.edu}. This work was supported in part by a grant of access to OpenAI models through the ChatGPT for Academic Researchers program.}
  \and
  Huy L.\ Nguyen\thanks{Khoury College of Computer Sciences, Northeastern University, \texttt{hu.nguyen@northeastern.edu}. This work was supported in part by NSF CCF 2311649.}
}
\date{}

\maketitle

\begin{abstract}
We consider the unconstrained submodular maximization problem in the adaptive query model
introduced by Balkanski and Singer (STOC 2018). In this model, the algorithm proceeds in rounds,
each of which queries the value of polynomially many sets, and the goal is to minimize the number of rounds of queries.
We give an algorithm that achieves a nearly-optimal $1/2-\epsilon$ 
approximation using a number of rounds that is an absolute constant in expectation and 
$O(\log(1/\epsilon))$ on every run. We also give a matching lower bound showing that the 
$O(\log(1/\epsilon))$ round complexity is best possible. This improves upon the prior work of 
Chen, Feldman and Karbasi (STOC 2019) and Ene, Nguyen and Vladu (2018) that achieved a $1/2-\epsilon$
approximation using $O(\log(1/\epsilon)/\epsilon)$ rounds of queries.
\end{abstract}

\section{Introduction}\label{sec:intro}

In unconstrained submodular maximization we are given a nonnegative submodular
function $f:2^{[n]}\to\R_{\ge0}$, $n\ge1$, through a value oracle, and we
seek a set $S\subseteq[n]$ with large value $f(S)$. Let $M=\max_S f(S)$.
The problem generalizes classical combinatorial optimization problems including maximum cut
and maximum directed cut. Feige, Mirrokni and Vondr\'ak~\cite{FMV11} gave
the first constant-factor approximations and showed that approximating
$M$ to a factor better than $1/2$ requires exponentially many value
queries. Buchbinder, Feldman, Naor and Schwartz~\cite{BFNS15} matched this
bound: their randomized double greedy algorithm achieves $M/2$ in
expectation with a linear number of queries. It decides the elements one
at a time, and each decision depends on the answers to the preceding
queries.

Balkanski and Singer~\cite{BS18} introduced the adaptive complexity of
submodular maximization, which counts the rounds of queries an algorithm
needs. In each round we submit a batch of exact value queries before
seeing its answers. The output need not have been queried.
Chen, Feldman and Karbasi~\cite{CFK19} and, independently, Ene, Nguyen
and Vladu~\cite{ENV18} gave the first algorithms achieving
$(1/2-\epsilon)M$ in a number of rounds independent of $n$, namely
$O(\epsilon^{-1}\log(1/\epsilon))$. Their algorithms are both variants of double greedy. Li, Liu and
Vondr\'ak~\cite{LLV20} showed that on every instance and for every
$\delta>0$, either their one round algorithm achieves $(1/2-\delta)M$ or their $O(\delta^{-2})$-round
algorithm achieve $(1/2+\Omega(\delta^2))M$.

We show that a constant expected number of rounds suffices for
$(1/2-\epsilon)$ approximation. With polynomially many queries, the optimal round
bound that holds on every run and for every $n$ is
$\Theta(\log(1/\epsilon))$ (Lemma~\ref{lem:worst}). All expectations
include the algorithm's randomness.

\begin{theorem}[Upper bound]\label{thm:upper}
For every $0<\epsilon\le1/2$, there is a randomized algorithm that returns
a set $S\subseteq[n]$ satisfying
\[
 \E f(S)\ge\left(\frac12-\epsilon\right)M+\frac{f(\varnothing)+f([n])}{4}.
\]
The algorithm makes $O(n/\epsilon+n\log(2n))$ value queries on every run.
Its number $T$ of adaptive rounds satisfies
\[
 \E T\le14,\qquad
 T\le2+\left\lceil\log_{13/12}(100/\epsilon)\right\rceil
 \quad\text{on every run}.
\]
\end{theorem}
\begin{theorem}[Lower bound]\label{thm:lower}
Fix an integer $m\ge3$. For every randomized algorithm using at most
$m-2$ adaptive rounds and $\exp(o(n))$ value queries, there are arbitrarily
large instances with $F(\zero)=F(\one)=0$ and $M>0$ on which its output
$S$ satisfies
\[
 \E f(S)\le\bigl(\tfrac12-2^{3-6m}\bigr)M.
\]
If the
algorithm makes at most $n^d$ queries for a fixed $d\ge1$, the bound
holds for every $n\ge\exp(\exp(C_d(m-1)))$, where $C_d$ depends only on $d$.
\end{theorem}

\heading{Additional related work.}
In addition to the works discussed above, there has also been a line of work
on non-adaptive algorithms that use only 
one round of queries \cite{FMV11,AUV26,CUV26}. Feige, Mirrokni and Vondr\'ak~\cite{FMV11}
show that a uniformly random subset achieves a $1/4$ approximation in expectation. They
also give a lower bound showing that this approximation is best possible for any algorithm
that makes a single round of polynomially many queries and is required to return one of the queried
sets. Adamczyk, Ueltzen, and Vondr\'ak~\cite{AUV26}
recently showed that a $1/4 - \epsilon$ guarantee is also achievable via a deterministic algorithm. This work 
shows that, for every fixed $\epsilon>0$, there is a family of polynomially many subsets of $[n]$ that contains a
$(1/4-\epsilon)$-approximate solution for every non-negative submodular function. Better approximation guarantees 
are known via algorithms that do not necessarily return one of the queried sets. Feige et al. give an algorithm 
with a $1/3 - o(1)$ approximation guarantee, and Hajiaghayi \cite{Haj26} obtains an improved approximation guarantee 
of $\sqrt{2}-1$.

Several other prior works have developed related inequalities to the key inequality in our algorithm, including
Li, Liu and Vondr\'ak~\cite{LLV20}, Roughgarden and Wang~\cite{RW18}, and Aggarwal and Lu~\cite{AL26},
In independent work, Quinn and Aggarwal \cite{QA26} also derive the same key inequality.

Our lower bound construction builds on several ideas from prior works, including the lower bounds of 
Balkanski and Singer~\cite{BS18} and Li, Liu and Vondr\'ak~\cite{LLV20} for the cardinality-constrained problem, 
and the symmetry gap technique of Vondr\'ak~\cite{Von13}.

\heading{Proof overview.}
Our algorithm uses the multilinear extension $F$ of the submodular function $f$, which we define in Section~\ref{sec:prelim}.
The algorithm is based on a strengthening of the classical inequality in the
double greedy algorithm. The classical inequality integrates the marginals of $F$ along
two line segments from $\zero$ and $\one$ to the solution to obtain a
vector field $g$. The key idea is that one can restrict the domain to 
the smaller box $[1/4,3/4]^n$ and still get $1/2$ approximation. A lot 
of relevant quantities stay within a constant factor inside the box as shown below.
The prior works \cite{CFK19,ENV18} also use initialization to restrict to larger boxes, which bounds a certain
gradient in a constant range but the box $[1/4,3/4]^n$ allows much stronger control to even individual coordinates.
Section~\ref{sec:balance} proves the inequality, which is reminiscent of
the inequality for strongly convex functions, except that it applies to 
the vector field $g$ instead of the gradient of some function. Section~\ref{sec:lipschitz} shows
that the vector field $g$ is Lipschitz. The algorithm is an adaptation of
an online convex optimization method for smooth functions, optimistic follow-the-regularized leader (FTRL), for our setting.
Section~\ref{sec:algorithm} describes the algorithm and proves its guarantees given oracle access to $g$.
Section~\ref{sec:samples} implements the approximate oracle for $g$ using value queries to $f$.

For the lower bound we construct a directed graph whose vertices have hidden labels that are sign vectors
in Section~\ref{sec:graph}. Section~\ref{sec:cuts} shows that the hidden cut based on the last sign of the hidden
labels is large whereas any cut that uses only the preceding signs has small value.
Section~\ref{sec:reveal} shows that in an idealized model, one round of queries cannot expose more than one coordinate
of the hidden labels. To obtain the same
result for value queries beyond what is allowed in the idealized model, we smoothen the cut function in
Section~\ref{sec:smooth} and replace vertices by random blocks of elements
in Section~\ref{sec:oracle}.
The construction is based on a cut function with a hidden partition, which is related to the idea from Feige, Mirrokni and Vondr\'ak~\cite{FMV11}.
Each round of query reveals one more layer of information, which is related to the idea from
 Balkanski and Singer~\cite{BS18} for the constrained setting.
Li, Liu and Vondr\'ak~\cite{LLV20} combined similar ideas for monotone functions under a cardinality constraint.
To get from an idealized setting to the setting where the algorithm can ask any query, 
the construction modifies the cut function so that, if the query is in the neighborhood of an idealized query,
the answer is the same as that to a closer, less idealized query, which is similar to the symmetry gap technique
of Vondr\'ak~\cite{Von13}.

\heading{Acknowledgments.} We used GPT 6.2, 6.3, Claude Opus 5.5, 5.6 in the development of this work from developing ideas, proofs, to writing. The authors take responsibility for the content of the paper and the correctness of the proof. 

\section{Preliminaries}\label{sec:prelim}

\heading{Notation.}
We use lowercase letters for vectors and uppercase letters for matrices. Thus $d$ is a vector, $D=\diag(d)$, and $\|v\|_D^2=v\tran Dv$. We write $\ee_i$ for the $i$th coordinate vector. A random vector such as $\xx$ has realizations $x$. We use uppercase letters for sets, events and scalar-valued functions as well.

The multilinear extension of $f$ is $F(p)=\E f(R_p)$ for $p\in[0,1]^n$,
where $R_p$ includes each $i$ independently with probability
$p_i$~\cite{CCPV11}. Let $\zero$ and $\one$ denote the all-zeros and
all-ones vectors, respectively. Then
\[
 F(\zero)=f(\varnothing),\qquad F(\one)=f([n]).
\]

\heading{Properties of the multilinear extension.}
For $i\notin T$, let
$m_i(T)=f(T\cup\{i\})-f(T)$ denote the marginal gain of adding $i$ to $T$.
Let $F_i=\partial_i F$ and $F_{ik}=\partial_i\partial_k F$.
Conditioning on the choice of $i$ in $R_p$ gives
\[
 F_i(p)=\E m_i(R_p\setminus\{i\}).
\]
If $p\le q$ coordinatewise, we can couple $R_p$ and $R_q$ by using
the same independent uniform thresholds for both sets. Since
$R_p\subseteq R_q$, diminishing returns implies $F_i(p)\ge F_i(q)$.
Moreover, $F_i(p)$ is independent of $p_i$. Thus $F_{ii}=0$ and
$F_{ik}\le0$ for $i\ne k$.

\section{A strong-convexity type inequality for solutions in $[1/4,3/4]^n$}
\label{sec:balance}

Fix a set $O\subseteq[n]$ with $f(O)=M$.
Let $c=\one/2$ and $\X=[-1/4,1/4]^n$. We write the vector of inclusion
probabilities as $p=c+x$, where $x\in\X$. Integrating the partial
derivatives of $F$ on the line segments from $\zero$ and $\one$ to $p$,
respectively, gives
\begin{align*}
 a_i(p)&=\int_0^1 F_i(tp)\,dt,
 & b_i(p)&=-\int_0^1 F_i((1-t)\one+tp)\,dt,\\
 h_i(p)&=a_i(p)+b_i(p),
 & d_i&=h_i(c).
\end{align*}
Let $D=\diag(d)$ and $d_\Sigma=\sum_i d_i$. The vector field used by the
algorithm is
\begin{equation}\label{field}
 g_i(x)=-(1-p_i)a_i(p)+p_i b_i(p).
\end{equation}
We can recover both integrals from $h_i(p)$ and $g_i(x)$, since
\begin{equation}\label{rays}
 a_i(p)=p_i h_i(p)-g_i(x),\qquad
 b_i(p)=(1-p_i)h_i(p)+g_i(x).
\end{equation}

Lemma~\ref{lem:comparison} below compares $F(p)$ with the optimum in a
form similar to the inequality for strongly convex functions. We first
explain how it relates to the analysis of the randomized double greedy
algorithm of Buchbinder, Feldman, Naor and Schwartz~\cite{BFNS15}.

\heading{Relation to the double greedy inequality.}
Double greedy starts with $X=\varnothing$ and $Y=[n]$ and processes the
elements one at a time. For element $i$, let
$a=f(X\cup\{i\})-f(X)$ and $b=f(Y\setminus\{i\})-f(Y)$, where $a+b\ge0$
by submodularity. The algorithm adds $i$ to $X$ with probability $p$ and
removes it from $Y$ otherwise, so $f(X)+f(Y)$ increases by $pa+(1-p)b$
in expectation. The analysis also follows the set $(O\cup X)\cap Y$,
which changes from $O$ to the output. By submodularity, its value
decreases in expectation by at most $(1-p)a$ if $i\in O$ and by at most
$pb$ if $i\notin O$. A $1/2$-approximation follows if $p$ satisfies
\[
 \max\{(1-p)a,\,pb\}\le\tfrac12\bigl(pa+(1-p)b\bigr).
\]
When $a,b\ge0$ are not both zero, double greedy uses $p=a/(a+b)$. Both
terms in the maximum are then equal to $ab/(a+b)$, and the slack in the
inequality is
\begin{equation}\label{slack}
 \frac{a^2+b^2}{2(a+b)}-\frac{ab}{a+b}
 =\frac{(a-b)^2}{2(a+b)}
 =2(a+b)\left(p-\tfrac12\right)^2 .
\end{equation}
We replace the paths followed by $X$, $Y$ and $(O\cup X)\cap Y$ with the
line segments from $\zero$, $\one$ and $\one_O$ to $p$. The averages
$a_i(p)$ and $b_i(p)$ take the place of $a$ and $b$, and $h_i(p)=a_i(p)+b_i(p)$ takes
the place of $a+b$. Let $x^O_i=1/4$ for $i\in O$ and $x^O_i=-1/4$ for
$i\notin O$. By \eqref{rays}, every $p=c+x$ satisfies
\[
 \tfrac12\bigl(p_ia_i(p)+(1-p_i)b_i(p)\bigr)
 -\begin{cases}(1-p_i)a_i(p)&\text{if }i\in O\\
               p_ib_i(p)&\text{if }i\notin O\end{cases}
 \;=\;2h_i(p)x_i^2-2g_i(x)(x_i-x^O_i).
\]
If $h_i(p)>0$, then $g_i(x)=0$ exactly when $p_i=a_i(p)/(a_i(p)+b_i(p))$,
the double greedy probability. The right-hand side is then
$2h_i(p)x_i^2$, which is the slack in \eqref{slack} since $x_i=p_i-1/2$.
For other values of $p_i$, the term involving $g_i(x)$ accounts for the
deviation from the double greedy probability. Summing over $i$ and
dividing by two gives the last two terms of \eqref{balance}.

Several other prior works have developed related inequalities including
Li, Liu and Vondr\'ak~\cite{LLV20}, who also keep the slack \eqref{slack},
Roughgarden and Wang~\cite{RW18}, who study the online variant, and Aggarwal and Lu~\cite{AL26},
who studied the constrained problem. A similar vector
field to $g$ also appeared in Aggarwal and Lu~\cite{AL26}. In independent work, Quinn and Aggarwal \cite{QA26}
also derive this inequality.

An immediate consequence of the lemma is that there is a
$1/2$-approximate solution inside $[1/4,3/4]^n$. In fact, a clipped
double greedy algorithm can find such a solution. We omit the details.

\begin{lemma}[Three-line inequality]\label{lem:comparison}
Let $x^O=(2\one_O-\one)/4\in\X$. For every $x\in\X$ and $p=c+x$,
\begin{equation}\label{balance}
 F(p)\ge\frac M2+\frac{F(\zero)+F(\one)}4
       -\ip{g(x)}{x-x^O}+\sum_i h_i(p)x_i^2 .
\end{equation}
Furthermore,
\begin{equation}\label{mass}
 0\le\frac23d_i\le h_i(p)\le2d_i,\qquad
 d_\Sigma=4F(c)-2\bigl(F(\zero)+F(\one)\bigr)\le4M .
\end{equation}
\end{lemma}

\begin{proof}
We consider the three line segments from $\zero$, $\one$ and $\one_O$
to $p$. The fundamental theorem of calculus on the first two segments
gives
\begin{equation}\label{lines}
 \begin{aligned}
 F(p)-F(\zero)
   &=\int_0^1\ip{\nabla F(tp)}p\,dt=\sum_i p_i a_i(p),\\
 F(p)-F(\one)
   &=\int_0^1\ip{\nabla F((1-t)\one+tp)}{p-\one}\,dt
     =\sum_i(1-p_i)b_i(p).
 \end{aligned}
\end{equation}
Averaging these identities and substituting \eqref{rays}, we obtain
\begin{align}
 F(p)-\frac{F(\zero)+F(\one)}2
 &=\frac12\sum_i\bigl(p_i a_i(p)+(1-p_i)b_i(p)\bigr)\notag\\
 &=\frac12\sum_i\bigl(p_i^2+(1-p_i)^2\bigr)h_i(p)
   +\frac12\sum_i(1-2p_i)g_i(x).\label{two-lines}
\end{align}

For the third segment, let $o(t)=(1-t)\one_O+tp$. Since
$tp\le o(t)\le(1-t)\one+tp$, we have
\[
 F_i(tp)\ge F_i(o(t))\ge F_i((1-t)\one+tp).
\]
The coefficient of $F_i(o(t))$ in $-\frac{d}{dt}F(o(t))$ is $1-p_i$
for $i\in O$ and $-p_i$ for $i\notin O$. Applying the upper bound for
the former coordinates and the lower bound for the latter, we obtain
\begin{align}
 M-F(p)
 &=\int_0^1\left(\sum_{i\in O}(1-p_i)F_i(o(t))
                 -\sum_{i\notin O}p_iF_i(o(t))\right)dt\notag\\
 &\le\sum_{i\in O}(1-p_i)a_i(p)+\sum_{i\notin O}p_i b_i(p)\notag\\
 &=\sum_i p_i b_i(p)-\ip{\one_O}{g(x)}\notag\\
 &=\sum_i p_i(1-p_i)h_i(p)+\ip{p-\one_O}{g(x)}.\label{comparison}
\end{align}
The last two equalities follow from \eqref{field} and \eqref{rays}.
Subtracting \eqref{comparison} from \eqref{two-lines} and using
$p=c+x$ and $\one_O=c+2x^O$ gives
\[
 2F(p)-M-\frac{F(\zero)+F(\one)}2
 \ge 2\sum_i x_i^2h_i(p)-2\ip{g(x)}{x-x^O}.
\]
This proves \eqref{balance}.

We next bound the variation of $h_i(p)$ over $[1/4,3/4]^n$. For
$0\le u\le1/2$ let
\[
 \phi_i(u)=F_i(u\one)-F_i((1-u)\one).
\]
By diminishing returns, $\phi_i$ is nonnegative and nonincreasing.
Substituting $t=2u$ in the definition of $h_i(c)$ gives
\[
 d_i=\int_0^1\phi_i(t/2)\,dt=2\int_0^{1/2}\phi_i(u)\,du.
\]
For every $0\le t\le1$ we have
\[
 (t/4)\one\le tp\le (1-t)\one+tp\le(1-t/4)\one .
\]
Consequently the integrand $F_i(tp)-F_i((1-t)\one+tp)$ in $h_i(p)$
is between zero and $\phi_i(t/4)$. It follows that
\[
 h_i(p)\le\int_0^1\phi_i(t/4)\,dt
          =4\int_0^{1/4}\phi_i(u)\,du\le2d_i.
\]
For $0\le t\le2/3$ we also have
$tp\le(3t/4)\one\le(1-3t/4)\one\le(1-t)\one+tp$.
Thus on this interval the same integrand is at least $\phi_i(3t/4)$, and
\[
 h_i(p)\ge\int_0^{2/3}\phi_i(3t/4)\,dt
          =\frac43\int_0^{1/2}\phi_i(u)\,du=\frac23d_i.
\]
Finally, evaluating \eqref{two-lines} at $p=c$ gives
$d_\Sigma=4F(c)-2(F(\zero)+F(\one))\le4M$.
\end{proof}

By the above lemma, combining \eqref{balance} and \eqref{mass}, we have
\begin{equation}\label{cert}
 F(c+x)\ge\frac M2+\frac{F(\zero)+F(\one)}4
     -\ip{g(x)}{x-x^O}+\frac23\|x\|_D^2 .
\end{equation}
It therefore suffices to find a random $x\in\X$ for which
$\E[\ip{g(x)}{x-x^O}-\tfrac23\|x\|_D^2]\le\epsilon M$.

\section{Lipschitz continuity of the vector field}\label{sec:lipschitz}

In this section, we show that the vector field $g$ is Lipschitz in the seminorm
defined by $D=\diag(d)$. For $r$ with $r_i=0$ whenever $d_i=0$, define
$\|r\|_*^2=\sum_{i:d_i>0}r_i^2/d_i$.
Then $|\ip{r}v|\le\|r\|_*\|v\|_D$ for every $v$, even if $D$ is singular.

\begin{lemma}[Lipschitz continuity of $g$]\label{lem:lipschitz}
For all $x,y\in\X$, the difference $g(x)-g(y)$ vanishes on coordinates
with $d_i=0$ and satisfies
\begin{equation}\label{lipschitz}
 \|g(x)-g(y)\|_*\le8\|x-y\|_D .
\end{equation}
\end{lemma}

\begin{proof}
Fix $x\in\X$ and let $p=c+x$. Define the symmetric matrices $W,Z$ by
\[
 W_{ik}=-\int_0^1 t F_{ik}(tp)\,dt,\qquad
 Z_{ik}=-\int_0^1 t F_{ik}((1-t)\one+tp)\,dt .
\]
By submodularity and multilinearity, $F_{ik}(\cdot)\le 0, F_{ii}(\cdot)=0$ so $W$ and $Z$ have nonnegative
entries and zero diagonals. Differentiating under the integral gives
$\partial_k a_i(p)=-W_{ik}$ and $\partial_k b_i(p)=Z_{ik}$.

By \eqref{lines},
$F(\zero)+\ip{p}{a(p)}=F(\one)+\ip{\one-p}{b(p)}$.
Differentiating with respect to $p_i$ and using symmetry gives
\begin{equation}\label{rows}
 h_i(p)=\sum_k\bigl(p_k W_{ik}+(1-p_k)Z_{ik}\bigr)
 \ge\tfrac14\sum_k(W_{ik}+Z_{ik}),
\end{equation}
since $p_k$ and $1-p_k$ are at least $1/4$.

Let $J(x)$ be the Jacobian of $g$. Differentiating \eqref{field} gives
\[
 J_{ii}(x)=h_i(p),\qquad
 J_{ik}(x)=(1-p_i)W_{ik}+p_iZ_{ik}\quad (k\ne i).
\]
The entries of $J(x)$ are nonnegative. Since $W$ and $Z$ are symmetric
and $p_k,1-p_k\le3/4$ for all $k$, \eqref{rows} and \eqref{mass} bound
both the row sums and the column sums of $J(x)$,
\[
 \max\left\{\sum_k J_{ik}(x),\sum_k J_{ki}(x)\right\}
 \le h_i(p)+\tfrac34\sum_k(W_{ik}+Z_{ik})
 \le4h_i(p)\le8d_i .
\]
In particular, if $d_i=0$, then row $i$ is zero. For $q\in\R^n$, Cauchy--Schwarz in each row gives
\[
 \|J(x)q\|_*^2
 \le \sum_{i:d_i>0}\frac{\sum_k J_{ik}(x)}{d_i}\sum_k J_{ik}(x)q_k^2
 \le 8\sum_k q_k^2\sum_i J_{ik}(x)
 \le64\|q\|_D^2 .
\]
Integrating $J(y+t(x-y))(x-y)$ over $0\le t\le1$ proves the lemma.
\end{proof}

\section{The algorithm and its guarantees}\label{sec:algorithm}

\subhead{Relation to online regret minimization}

Suppose that we know $D$ and can evaluate $g$ exactly. In online
linear optimization we choose a point $x_j\in\X$ before seeing the
linear loss at stage $j$. We measure regret by comparing our cumulative
loss with that of any fixed $z\in\X$ on the same sequence of losses.
Here, once we choose $x_j$, we evaluate $g(x_j)$ and take the loss
to be $u\mapsto\ip{g(x_j)}u$. Thus our excess loss at stage $j$ is
$\ip{g(x_j)}{x_j-z}$, exactly the inner product in \eqref{cert}
when $z=x^O$.

We want a $(1/2-\epsilon)$-approximation, so the excess loss may cost
at most $\epsilon M$ in \eqref{cert}. If we round a uniformly random
iterate among $x_1,\ldots,x_N$, the expected excess loss is the regret
divided by $N$, so we need regret at most $\epsilon MN$. Standard
regret bounds for online linear optimization grow as $\sqrt N$. Even
when the losses have scale $M$, they give total regret of order
$M\sqrt N$, so $N$ must be of order $\epsilon^{-2}$. If we aim for a
constant expected number of stages, we need a regret guarantee well beyond
the $\sqrt N$ bound.

The algorithm will use nonuniform sampling probabilities for the iterates. Let $w_j=\alpha^{j-1}$
with $\alpha=12/13$, let $W=\sum_{j=1}^N w_j$, and we choose $x_J$ with
$\Pr(J=j)=w_j/W$. 
The key idea is that the positive quadratic term in \eqref{cert} allows us to subtract
$\tfrac23\|x_j\|_D^2$ from the excess loss at every stage. For each fixed $z\in\X$, we seek the bound
\[
 \underbrace{\sum_{j=1}^N w_j\ip{g(x_j)}{x_j-z}}_{\text{weighted regret against }z}
 -\frac23\sum_{j=1}^N w_j\|x_j\|_D^2
 \le 8w_N\|z\|_D^2.
\]
Indeed, taking $z=x^O$ and averaging \eqref{cert} with these weights gives
\[
 \E F(c+x_J)\ge\frac M2+\frac{F(\zero)+F(\one)}4
                    -\frac{8w_N}{W}\|x^O\|_D^2 .
\]
Since $\|x^O\|_D^2=d_\Sigma/16\le M/4$, the error decreases geometrically
with $N$ even though the expected number of stages stays bounded.

\subhead{Adapting optimistic FTRL}

Follow-the-Regularized-Leader (FTRL) minimizes the sum of the past losses
and a regularizer. Optimistic FTRL also includes a prediction of the
current loss~\cite[Section~2.1]{RS13}.
We apply this method to the weighted losses $w_j\ip{g(x_j)}u$,
predicting $g(x_j)$ by $g(x_{j-1})$ and starting at $x_0=\zero$.
The desired bound follows from three main ingredients, the third of which is
the key differentiating feature of our setting compared with the standard setting.
For the analysis, set $x_{N+1}=z$.

\heading{Lipschitz continuity.}
By Lemma~\ref{lem:lipschitz}, the error in predicting $w_j g(x_j)$ by
$w_j g(x_{j-1})$ in the direction $x_j-x_{j+1}$ is at most
\[
 8w_j\|x_j-x_{j-1}\|_D\|x_{j+1}-x_j\|_D .
\]

\heading{Stability.}
The quadratic regularizer $8w_j\|u\|_D^2$ contributes the negative term
$-8w_j\|x_{j+1}-x_j\|_D^2$ to the regret bound. Bounding $2\|x_j-x_{j-1}\|_D\|x_{j+1}-x_j\|_D\le \|x_j-x_{j-1}\|_D^2 + \|x_{j+1}-x_{j}\|_D^2$ lets us absorb
the prediction errors when we sum over the stages.

\heading{Decreasing regularization.}
The coefficient of $\|u\|_D^2$ in our potential decreases from
$(26/3)w_j$ to $(26/3)w_{j+1}=8w_j$. Evaluated at $x_j$, the decrease
is exactly $\tfrac23 w_j\|x_j\|_D^2$, the gain from product rounding.
The final coefficient is $8w_N$, which gives the desired bound at $z$.

Lemma~\ref{lem:weighted} accounts for the sampling error when we estimate $D$ and $g$.

\subhead{The algorithm}

Let $0<\epsilon\le1/2$ and set
\[
 \tau=\epsilon/100,\qquad \alpha=12/13,\qquad
 w_0=1,\qquad w_j=\alpha^{j-1}\quad(j\ge1).
\]
Let $N$ be the least positive integer such that $w_N\le\tau$ and let
$W=\sum_{j=1}^N w_j$. We use the weights $w_j$ both in the update
and in the choice of the point to round.

The following algorithm implements Theorem~\ref{thm:upper}. At the beginning
of stage $j$ we have the weighted sum $s_j=\sum_{k=1}^{j-1}w_k\widehat g_k$.
Section~\ref{sec:samples} shows how to estimate $d$ and $g$ using value queries.

\begin{enumerate}
\item Draw $J$ independently of all the samples used below, with
$\Pr(J=j)=w_j/W$ for $1\le j\le N$. Set $x_0=s_1=\zero$.
Use one batch of queries to construct the sampling densities and a
second batch to obtain $\widehat d\ge\zero$ and $\widehat g_0$,
estimates of $d$ and $g(x_0)$, respectively. Set
$\widehat D=\diag(\widehat d)$.

\item For $j=1,\ldots,J$, compute
\begin{equation}\label{step}
 x_j\in\arg\min_{u\in\X}
 \left\{\ip{s_j+w_j\widehat g_{j-1}}u+8w_j\|u\|_{\widehat D}^2\right\}.
\end{equation}
If $j<J$, use one fresh batch of queries to obtain $\widehat g_j$
at $x_j$ and set $s_{j+1}=s_j+w_j\widehat g_j$.

\item Return $S=R_{c+x_J}$, including each element $i$ independently
with probability $1/2+x_{J,i}$.
\end{enumerate}

\heading{Computing the update.}
The linear term in \eqref{step} combines the cumulative estimated loss
$s_j$ with the prediction $w_j\widehat g_{j-1}$. The minimization
separates over coordinates. If $\widehat d_i>0$, the minimizer is
\[
 x_{j,i}=\operatorname{proj}_{[-1/4,1/4]}
 \left(-\frac{s_{j,i}+w_j\widehat g_{j-1,i}}{16w_j\widehat d_i}\right).
\]
If $\widehat d_i=0$, the objective is linear in $u_i$. We take
$x_{j,i}=-1/4$ when $s_{j,i}+w_j\widehat g_{j-1,i}\ge0$ and
$x_{j,i}=1/4$ otherwise. Computing $x_j$ requires no queries.

For the analysis, generate all $N$ stages independently of the draw of
$J$, including the estimate $\widehat g_N$ and the sum $s_{N+1}$.
The algorithm uses this sequence only through the computation of $x_J$.
Consequently,
\begin{equation}\label{rounding}
 \E f(S)=\E F(c+x_J)=\frac1W\sum_{j=1}^N w_j\,\E F(c+x_j).
\end{equation}

Let $\xi_j=\widehat g_j-g(x_j)$. We assume that $\widehat d-d$ and
$\xi_j$ vanish on coordinates with $d_i=0$. For $j\ge1$, let $\mathcal H_j$
denote the history up to the choice of $x_j$, before sampling
$\widehat g_j$. We assume $\E[\xi_j\mid\mathcal H_j]=\zero$ and
\begin{equation}\label{noise}
 \E\|\widehat d-d\|_*^2\le\frac{\tau d_\Sigma}{16},\qquad
 \E\|\xi_j\|_*^2\le\frac{\tau d_\Sigma}{\sqrt{w_j}}
 \quad(0\le j\le N).
\end{equation}
The expectations in \eqref{noise} include the randomness of the first
batch. In particular, we will not need simultaneous relative error
bounds for the entries of $\widehat d$.

\subhead{The weighted regret bound}

We now prove the bound from the beginning of the section, accounting
for the additional error from estimating $d$ and $g$.

\begin{lemma}\label{lem:weighted}
Under the assumptions above, for every fixed $z\in\X$,
\begin{equation}\label{weighted}
 \sum_{j=1}^N w_j\,\E\!\left[\ip{g(x_j)}{x_j-z}
                         -\tfrac23\|x_j\|_D^2\right]
 \le 8w_N\|z\|_D^2+9\tau d_\Sigma\sum_{j=1}^N\sqrt{w_j}.
\end{equation}
\end{lemma}

\begin{proof}
For $1\le j\le N+1$ and $u\in\X$, let
\[
 \Phi_j(u)=\ip{s_j}u+\frac{26}{3}w_j\|u\|_D^2 .
\]
We use the true matrix $D$ in the analysis, although the update uses
$\widehat D$. We chose $\alpha=12/13$ so that
$(26/3)w_{j+1}=8w_j$ and $(26/3)(w_j-w_{j+1})=(2/3)w_j$.
It follows that
\begin{equation}\label{potential}
 \Phi_{j+1}(u)-\Phi_j(u)
 =w_j\left(\ip{\widehat g_j}u-\tfrac23\|u\|_D^2\right).
\end{equation}
The decrease in the quadratic coefficient gives precisely the term
$-\tfrac23 w_j\|x_j\|_D^2$ needed in \eqref{weighted} when $u=x_j$.
To sum \eqref{potential} at these points, we first compare
$\Phi_{j+1}(x_j)$ and $\Phi_{j+1}(x_{j+1})$.

The gradient of $\Phi_{j+1}$ at $x_j$ differs from the gradient of
the objective in \eqref{step} by $w_j r_j$, where
\[
 r_j=\widehat g_j-\widehat g_{j-1}-16(\widehat D-D)x_j .
\]
Indeed, the two gradients are $s_j+w_j(\widehat g_j+16Dx_j)$ and
$s_j+w_j(\widehat g_{j-1}+16\widehat D x_j)$, respectively.
By the first-order optimality condition for \eqref{step}, the latter
has nonnegative inner product with $u-x_j$ for every $u\in\X$.
Expanding the quadratic $\Phi_{j+1}$ about $x_j$, we obtain
\begin{align*}
 \Phi_{j+1}(u)-\Phi_{j+1}(x_j)
 &=\ip{\nabla\Phi_{j+1}(x_j)}{u-x_j}+8w_j\|u-x_j\|_D^2\\
 &\ge w_j\ip{r_j}{u-x_j}+8w_j\|u-x_j\|_D^2 .
\end{align*}

Set $x_{N+1}=z$ and let $\delta_j=\|x_j-x_{j+1}\|_D$ for $0\le j\le N$.
Applying the last inequality to $u=x_{j+1}$ and using \eqref{potential}
at $x_j$ gives
\begin{equation}\label{tel}
 \begin{aligned}
 w_j\left(\ip{\widehat g_j}{x_j}-\tfrac23\|x_j\|_D^2\right)
 &\le\Phi_{j+1}(x_{j+1})-\Phi_j(x_j)\\
 &\quad+w_j\left(\ip{r_j}{x_j-x_{j+1}}-8\delta_j^2\right).
 \end{aligned}
\end{equation}

We split $r_j$ into the change in $g$ and the sampling error,
\[
 r_j=g(x_j)-g(x_{j-1})+e_j,\qquad
 e_j=\xi_j-\xi_{j-1}-16(\widehat D-D)x_j .
\]
By Lemma~\ref{lem:lipschitz} and Cauchy--Schwarz,
\begin{align}
 \ip{r_j}{x_j-x_{j+1}}
 &\le 8\delta_{j-1}\delta_j+\|e_j\|_*\delta_j\notag\\
 &\le 4\delta_{j-1}^2+\tfrac{17}4\delta_j^2+\|e_j\|_*^2 .
 \label{cross}
\end{align}
Here we used $\|e_j\|_*\delta_j\le\|e_j\|_*^2+\delta_j^2/4$.
Since $|16x_{j,i}|\le4$ for every $i$, the triangle inequality in
$L^2$ and \eqref{noise} give
\begin{align*}
 \bigl(\E\|e_j\|_*^2\bigr)^{1/2}
 &\le \bigl(\E\|\xi_j\|_*^2\bigr)^{1/2}
     +\bigl(\E\|\xi_{j-1}\|_*^2\bigr)^{1/2}
     +4\bigl(\E\|\widehat d-d\|_*^2\bigr)^{1/2}\\
 &\le 2\left(\frac{\tau d_\Sigma}{\sqrt{w_j}}\right)^{1/2}
     +4\left(\frac{\tau d_\Sigma}{16}\right)^{1/2}
 \le 3\left(\frac{\tau d_\Sigma}{\sqrt{w_j}}\right)^{1/2},
\end{align*}
where the second inequality uses $w_{j-1}\ge w_j$.

Substituting \eqref{cross} in \eqref{tel} and summing over $j$ gives
\begin{align*}
 &\sum_{j=1}^N w_j\left(\ip{\widehat g_j}{x_j}-\tfrac23\|x_j\|_D^2\right)\\
 &\qquad\le \Phi_{N+1}(z)-\Phi_1(x_1)
   +\sum_{j=1}^N w_j\left(4\delta_{j-1}^2-\tfrac{15}4\delta_j^2
                              +\|e_j\|_*^2\right).
\end{align*}
Since $x_0=s_1=\zero$, we have $\Phi_1(x_1)=(26/3)\delta_0^2$.
Collecting the terms involving squared distances gives
\[
 \left(4-\tfrac{26}3\right)\delta_0^2
 +\sum_{j=1}^{N-1}w_j\left(4\alpha-\tfrac{15}4\right)\delta_j^2
 -\tfrac{15}4w_N\delta_N^2\le0,
\]
where $4\alpha-15/4=-3/52$. Finally,
\[
 \Phi_{N+1}(z)=\sum_{j=1}^N w_j\ip{\widehat g_j}z+8w_N\|z\|_D^2 .
\]
Substituting this expression and moving the sum to the left gives
\[
 \sum_{j=1}^N w_j\left(\ip{\widehat g_j}{x_j-z}
                         -\tfrac23\|x_j\|_D^2\right)
 \le 8w_N\|z\|_D^2+\sum_{j=1}^N w_j\|e_j\|_*^2.
\]
The point $x_j$ is fixed before we draw $\widehat g_j$. Thus
\begin{align*}
 \E\ip{\widehat g_j}{x_j-z}
 &=\E\ip{\E[\widehat g_j\mid\mathcal H_j]}{x_j-z}
 =\E\ip{g(x_j)}{x_j-z}.
\end{align*}
Taking expectations and substituting
$w_j\E\|e_j\|_*^2\le9\tau d_\Sigma\sqrt{w_j}$ proves \eqref{weighted}.
\end{proof}

\subhead{Approximation and number of rounds}

\begin{lemma}\label{lem:update}
Under the assumptions of Lemma~\ref{lem:weighted}, the algorithm returns
a set $S$ satisfying
\[
 \E f(S)\ge(\tfrac12-\epsilon)M+\tfrac14\bigl(F(\zero)+F(\one)\bigr).
\]
Its number $T$ of adaptive rounds satisfies $T\le1+N$, $\E T\le14$
and $\Pr(T>1+k)\le\alpha^k$ for every integer $k\ge0$.
\end{lemma}

\begin{proof}
Applying \eqref{cert} at each $x_j$ in \eqref{rounding} and using
\eqref{weighted} with $z=x^O$, we obtain
\begin{align*}
 \E f(S)
 &\ge\frac M2+\frac{F(\zero)+F(\one)}4
 -\frac1W\sum_{j=1}^N w_j\,\E\!\left[
       \ip{g(x_j)}{x_j-x^O}-\tfrac23\|x_j\|_D^2\right]\\
 &\ge\frac M2+\frac{F(\zero)+F(\one)}4
 -\underbrace{\frac{8w_N}W\|x^O\|_D^2}_{\text{terminal error}}
 -\underbrace{\frac{9\tau d_\Sigma}W
             \sum_{j=1}^N\sqrt{w_j}}_{\text{sampling error}} .
\end{align*}
Each entry of $x^O$ has absolute value $1/4$, so
$\|x^O\|_D^2=d_\Sigma/16$. Since $w_N\le\tau$ and $W\ge1$, the
terminal error is at most $\tau d_\Sigma/2$. For the sampling error,
summing the two geometric series gives
\[
 \frac{\sum_{j=1}^N\sqrt{w_j}}{W}
 =\frac{1-\alpha^{N/2}}{1-\sqrt\alpha}\cdot
   \frac{1-\alpha}{1-\alpha^N}
 =\frac{1+\sqrt\alpha}{1+\alpha^{N/2}}\le2.
\]
By \eqref{mass}, the sum of the two errors is at most
$(1/2+18)\tau d_\Sigma\le74\tau M\le\epsilon M$.

There are two initial query batches and one batch for each $j<J$.
Thus $T=1+J\le1+N=2+\lceil\log_{13/12}(100/\epsilon)\rceil$.
For $0\le k\le N$ we have
\[
 \Pr(T>1+k)=\Pr(J>k)=\frac{\alpha^k-\alpha^N}{1-\alpha^N}\le\alpha^k.
\]
For $k>N$ this probability is zero. Summing over $k$ gives
$\E T\le1+\sum_{k\ge0}\alpha^k=14$.
\end{proof}

\section{Constructing the sampling oracle}\label{sec:samples}

We now give the value-query implementation of the estimates used in
Section~\ref{sec:algorithm}. Recall that $p=c+x$ and
\[
 d_i=\int_0^1\phi_i(t/2)\,dt,\qquad
 g_i(x)=-(1-p_i)a_i(p)+p_i b_i(p).
\]
The same sampling density will be used to estimate $d_i$ and to evaluate
$g_i$ at all the points requested by the algorithm.

\begin{lemma}[Sampling oracle]\label{lem:sampling}
One batch of $O(n\log(2n))$ value queries determines the coordinates
with constant marginal and constructs a sampling density for every
other coordinate. A second batch gives a nonnegative estimate
$\widehat d$ of $d$ and an estimate $\widehat g_0$ of $g(x_0)$.
For each subsequent point $x_j$ chosen from the preceding history,
one fresh batch gives an estimate $\widehat g_j$ with conditional mean
$g(x_j)$. The estimates satisfy \eqref{noise} and are exact on
coordinates with $d_i=0$. The total number of queries through stage
$N$ is $O(n\log(2n)+n/\epsilon)$ on every run.
\end{lemma}

We first give a second moment bound for a difference of marginals and
then use it to construct the sampling densities. We will prove
Lemma~\ref{lem:sampling} by bounding the variance of each estimate
in terms of the corresponding density.

\heading{Differences of marginals.}
Fix $i\in[n]$ and let $T_u$ include each element of $[n]\setminus\{i\}$
independently with probability $u$. By diminishing returns,
\[
 m_i([n]\setminus\{i\})\le m_i(T)\le m_i(\varnothing)
 \qquad(T\subseteq[n]\setminus\{i\}).
\]
Let $R_i=m_i(\varnothing)-m_i([n]\setminus\{i\})=\phi_i(0)$.
All the extremal marginals $m_i([n]\setminus\{i\}), m_i(\varnothing)$ can be determined in one batch of $O(n)$
queries. If $R_i=0$, then $m_i$ is constant, $d_i=0$ and
$g_i(x)=-m_i(\varnothing)$ for every $x\in\X$.

For $0\le t\le1$, couple $T_{t/2}$ and $T_{1-t/2}$ by using the same
uniform threshold for each element in the two sets. Then
\begin{equation}\label{difference}
 \Delta_i(t)=m_i(T_{t/2})-m_i(T_{1-t/2})\ge0,\qquad
 \E\Delta_i(t)=\phi_i(t/2).
\end{equation}
With probability $(1-t)^{n-1}$ all thresholds lie in $(t/2,1-t/2]$.
On this event $T_{t/2}=\varnothing$ and $T_{1-t/2}=[n]\setminus\{i\}$,
so $\Delta_i(t)=R_i$. Consequently,
\begin{equation}\label{range}
 d_i=\int_0^1\E\Delta_i(t)\,dt
 \ge R_i\int_0^1(1-t)^{n-1}\,dt=\frac{R_i}{n}.
\end{equation}
In particular $d_i=0$ if and only if $m_i$ is constant.

\begin{lemma}\label{lem:product}
Let $0<u\le1/4$ and let $S_1,S_2$ be random subsets of
$[n]\setminus\{i\}$. In each set the elements are included independently
with probabilities in $[2u,1-2u]$. For any coupling of the two sets,
\begin{equation}\label{product}
 \E\bigl|m_i(S_1)-m_i(S_2)\bigr|^2\le8\phi_i(u)^2 .
\end{equation}
\end{lemma}

\begin{proof}
Let $X=m_i(T_u)$ and $Y=m_i(T_{1-u})$, and let $X',Y'$ be independent
copies of $X,Y$, respectively. We first show that, in stochastic order,
\begin{equation}\label{stochastic}
 \max\{Y,Y'\}\preceq m_i(S_k)\preceq\min\{X,X'\}
 \qquad(k=1,2).
\end{equation}
Indeed, the union of two independent copies of $T_u$ includes each
element independently with probability $2u-u^2\le2u$. We can couple
this union with $S_k$ so that the union is contained in $S_k$. Thus
$m_i(S_k)$ is at most the marginal of the union, which in turn is at
most the marginal of either copy. Similarly, the intersection of two
independent copies of $T_{1-u}$ includes each element independently
with probability $(1-u)^2\ge1-2u$. We can couple this intersection
with $S_k$ so that it contains $S_k$, proving the other inequality.
These comparisons concern the distribution of each $S_k$ separately.

Taking expectations in \eqref{stochastic} and expanding the maximum
and the minimum, we obtain
\[
 \E Y+\tfrac12\E|Y-Y'|
 \le \E m_i(S_k)\le \E X-\tfrac12\E|X-X'|.
\]
Since $\E X-\E Y=\phi_i(u)$, this implies
\begin{equation}\label{spread}
 \tfrac12\E|X-X'|+\tfrac12\E|Y-Y'|\le\phi_i(u).
\end{equation}

Let $b=\E Y$ and write $a_+=\max\{a,0\}$. Using the upper bound in
\eqref{stochastic} and $\min\{a,c\}^2\le ac$ for $a,c\ge0$, we have
\begin{align*}
 \E(m_i(S_1)-b)_+^2
 &\le\E\min\{(X-b)_+,(X'-b)_+\}^2\\
 &\le\E[(X-b)_+(X'-b)_+]=\bigl(\E(X-b)_+\bigr)^2.
\end{align*}
The lower bound in \eqref{stochastic} similarly gives
$\E(b-m_i(S_2))_+^2\le(\E(b-Y)_+)^2$.
Since $b\le\E X'$, Jensen's inequality conditional on $X$ gives
$\E(b-X)_+\le\E(X'-X)_+=\tfrac12\E|X-X'|$.
Likewise $\E(b-Y)_+\le\tfrac12\E|Y-Y'|$. By the triangle inequality
in $L^2$ and \eqref{spread},
\begin{align*}
 \bigl\|(m_i(S_1)-m_i(S_2))_+\bigr\|_{L^2}
 &\le\E(X-b)_++\E(b-Y)_+\\
 &=\phi_i(u)+\E(b-X)_++\E(b-Y)_+\\
 &\le2\phi_i(u).
\end{align*}
Interchanging $S_1$ and $S_2$ gives the same bound for the negative
part. Adding the squares of the two bounds proves \eqref{product}.
\end{proof}

\heading{Learning a density for each coordinate.}
The inclusion probabilities used in evaluating $g_i(x)$ at time $t$
lie in $[t/4,1-t/4]$. Thus Lemma~\ref{lem:product}, applied with $u=t/8$,
bounds the second moment of a difference of marginals by $8\phi_i(t/8)^2$.
If we sample $t$ from a density $\rho_i$ and divide the difference by
$\rho_i(t)$, the resulting second moment is bounded by
$8\int_0^1\phi_i(t/8)^2/\rho_i(t)\,dt$. The next lemma shows that we
can control this integral in expectation using a constant number of
samples on each of $O(\log(2n))$ intervals.

\begin{lemma}\label{lem:density}
In a single batch of $O(n\log(2n))$ queries we can determine the
values $R_i$ and, for each $i$ with $R_i>0$, construct a positive
piecewise constant density $\rho_i$ on $(0,1]$ such that
\begin{equation}\label{density}
 \E\int_0^1\frac{\phi_i(t/8)^2}{\rho_i(t)}\,dt\le648d_i^2 .
\end{equation}
\end{lemma}

\begin{proof}
Fix a coordinate $i$. Let $L=\lceil\log_2 n\rceil$ and, for $\ell\ge0$,
let $b_\ell=2^{-\ell}$, $I_\ell=(b_{\ell+1},b_\ell]$ and
$\lambda_\ell=|I_\ell|=b_\ell/2$. For each $0\le\ell<L$, take the
average $\widehat v_\ell$ of $512$ independent samples of
$\Delta_i(b_\ell/8)$. By \eqref{difference}, its mean is
$v_\ell=\phi_i(b_\ell/16)$. Use independent samples for different
intervals. All these queries are made together with the extremal marginal
queries for all coordinates, before the values $R_i$ are known.

Suppose $R_i>0$. For $\ell\ge L$, set
$v_\ell=\widehat v_\ell=e_\ell=R_i$. In decreasing order of $\ell$
from $L-1$ to $0$, set
\[
 e_\ell=\widehat v_\ell+\tfrac14e_{\ell+1}.
\]
The density and its normalizing constant are
\[
 \rho_i(t)=\frac{e_\ell}{Z}\quad(t\in I_\ell),\qquad
 Z=\sum_{\ell\ge0}\lambda_\ell e_\ell
   =\sum_{\ell<L}\lambda_\ell e_\ell+b_LR_i .
\]
The term $e_{\ell+1}/4$ makes the density positive even when all the
samples on $I_\ell$ are zero. Since the density is constant on
$(0,b_L]$, sampling from it requires only $L+1$ intervals.

We first bound $\E Z$. For $t\in I_\ell$ and $\ell<L$, monotonicity gives
\[
 \phi_i(t/8)\le v_\ell=\phi_i(b_\ell/16)\le\phi_i(t/16).
\]
For $\ell\ge L$ we have $\phi_i(t/8)\le R_i=v_\ell$. Thus, by
\eqref{range} and $b_L\le1/n$,
\[
 \bar v:=\sum_{\ell\ge0}\lambda_\ell v_\ell
 \le 16\int_0^{1/16}\phi_i(u)\,du+b_LR_i\le8d_i+d_i=9d_i.
\]
Taking expectations in the recursion for $e_\ell$ and using
$\lambda_\ell=2\lambda_{\ell+1}$, we obtain
\[
 \E Z=\bar v+\tfrac14\sum_{\ell<L}\lambda_\ell\E e_{\ell+1}
 \le \bar v+\tfrac12\E Z .
\]
In particular, $\E Z\le2\bar v\le18d_i$.

It remains to bound the contribution of the intervals on which
$\widehat v_\ell$ underestimates $v_\ell$. Since $\phi_i(t/8)\le v_\ell$
on $I_\ell$, we have
\[
 \E\int_0^1\frac{\phi_i(t/8)^2}{\rho_i(t)}\,dt
 \le\sum_{\ell\ge0}\lambda_\ell\Gamma_\ell,\qquad
 \Gamma_\ell=\E\left[\frac{Zv_\ell^2}{e_\ell}\right].
\]
We claim that for every $\ell\ge0$,
\begin{equation}\label{recurrence}
 \Gamma_\ell\le2v_\ell\E Z+\tfrac14\Gamma_{\ell+1}.
\end{equation}
The claim is immediate if $v_\ell=0$ or $\ell\ge L$. Otherwise, by
Lemma~\ref{lem:product} with $u=b_\ell/32$,
\[
 \Var(\widehat v_\ell)
 \le\frac8{512}\phi_i(b_\ell/32)^2\le\frac{v_{\ell+1}^2}{64}.
\]
Let $A=\{\widehat v_\ell<v_\ell/2\}$. Chebyshev's inequality gives
$\Pr(A)\le v_{\ell+1}^2/(16v_\ell^2)$. On the complement of $A$,
$e_\ell\ge v_\ell/2$, and on $A$ we use $e_\ell\ge e_{\ell+1}/4$.
It follows that
\[
 \Gamma_\ell\le2v_\ell\E Z+
 4v_\ell^2\E\left[\frac{Z\one_A}{e_{\ell+1}}\right].
\]
To bound the second term, condition on the estimates at all other
intervals, denoted by $\mathcal F$. Then $e_{\ell+1}$ is fixed and
$Z$ is a nondecreasing function of $\widehat v_\ell$. Conditioning
further on $\widehat v_\ell<v_\ell/2$ can only decrease its mean.
Since $\widehat v_\ell$ is independent of $\mathcal F$, we have
$\E[Z\one_A\mid\mathcal F]\le\E[Z\mid\mathcal F]\Pr(A)$.
Dividing by $e_{\ell+1}$ and taking expectations gives
\[
 4v_\ell^2\E\left[\frac{Z\one_A}{e_{\ell+1}}\right]
 \le4v_\ell^2\Pr(A)\E\left[\frac{Z}{e_{\ell+1}}\right]
 \le\tfrac14\Gamma_{\ell+1},
\]
proving \eqref{recurrence}.

Let $\Gamma=\sum_{\ell\ge0}\lambda_\ell\Gamma_\ell$. This sum is finite since
$e_\ell\ge4^{-L}R_i$ and $\E Z\le18d_i$. Multiplying \eqref{recurrence}
by $\lambda_\ell$ and summing over $\ell$, we obtain
\[
 \Gamma\le2\bar v\,\E Z+\tfrac14\sum_{\ell\ge0}\lambda_\ell\Gamma_{\ell+1}
 \le2\bar v\,\E Z+\tfrac12\Gamma .
\]
Hence $\Gamma\le4\bar v\,\E Z\le4\cdot9d_i\cdot18d_i=648d_i^2$, as claimed.
\end{proof}

\begin{proof}[Proof of Lemma~\ref{lem:sampling}]
Use the first batch of Lemma~\ref{lem:density}. For $R_i=0$, set
$\widehat d_i=0$ and $\widehat g_{j,i}=-m_i(\varnothing)$ for every
$j$. For the remainder of the proof fix $i$ with $R_i>0$. We condition
on the preceding history, which determines the density $\rho_i$ and
the point $p=c+x$ at which a field evaluation is requested. All
samples below use fresh randomness.

\heading{Estimating the diagonal entries.}
Draw $t$ with density $\rho_i$ and return $\Delta_i(t)/\rho_i(t)$.
By \eqref{difference} this sample is nonnegative and its conditional
mean is $\int_0^1\phi_i(t/2)\,dt=d_i$. Both inclusion probabilities
$t/2$ and $1-t/2$ belong to $[t/4,1-t/4]$. Thus by
Lemma~\ref{lem:product} the conditional second moment is at most
\[
 \int_0^1\frac{\E[\Delta_i(t)^2]}{\rho_i(t)}\,dt
 \le8\int_0^1\frac{\phi_i(t/8)^2}{\rho_i(t)}\,dt .
\]

\heading{A vector field evaluation at a requested point.}
Draw $t$ with density $\rho_i$. With probability $1-p_i$ sample a
marginal $Y$ at $tp$, and with probability $p_i$ sample it at
$(1-t)\one+tp$. Independently sample a marginal $K$ at $c$. Here a
marginal at $q$ is $m_i(R_q\setminus\{i\})$. Return
\begin{equation}\label{sample}
 -K-\frac{Y-K}{\rho_i(t)} .
\end{equation}
Subtracting $K$ before dividing by the density removes any constant
part of the marginal. Indeed, since $\E K=F_i(c)$, the
conditional mean of \eqref{sample} is
\begin{align*}
 &-F_i(c)-\int_0^1\bigl((1-p_i)F_i(tp)
                  +p_i F_i((1-t)\one+tp)-F_i(c)\bigr)\,dt\\
 &\qquad=-(1-p_i)a_i(p)+p_i b_i(p)=g_i(x).
\end{align*}

\heading{Conditional variance.}
For either choice of the segment, all inclusion probabilities for
elements other than $i$ lie in $[t/4,1-t/4]$. Applying
Lemma~\ref{lem:product} conditional on $t$ and the choice of segment
gives $\E[(Y-K)^2\mid t]\le8\phi_i(t/8)^2$. For an independent copy
$K'$ of $K$, the same lemma at $u=1/8$ gives
\[
 \Var(K)=\tfrac12\E(K-K')^2\le4\phi_i(1/8)^2\le64d_i^2,
\]
where we used
$\phi_i(1/8)\le8\int_0^{1/8}\phi_i(u)\,du\le4d_i$.
By $\Var(U+V)\le2\Var(U)+2\E V^2$, the conditional variance of
\eqref{sample} is at most
\begin{equation}\label{variance}
 128d_i^2+16\int_0^1\frac{\phi_i(t/8)^2}{\rho_i(t)}\,dt .
\end{equation}
This also bounds the conditional variance of the sample for $d_i$.

\heading{Mean squared error and query count.}
The bound in \eqref{variance} depends only on the first batch and
holds for every choice of $p$ in the box. By Lemma~\ref{lem:density},
its expectation over the first batch is at most
$(128+16\cdot648)d_i^2\le2^{14}d_i^2$. Average
$\lceil2^{18}/\tau\rceil$ independent samples for $\widehat d_i$ and
$\lceil2^{14}\sqrt{w_j}/\tau\rceil$ for $\widehat g_{j,i}$, including
$j=0$. Dividing the conditional variance bound by the respective
sample counts and then taking expectations gives
\[
 \E(\widehat d_i-d_i)^2\le\frac{\tau d_i^2}{16},\qquad
 \E(\widehat g_{j,i}-g_i(x_j))^2\le\frac{\tau d_i^2}{\sqrt{w_j}}.
\]
Dividing by $d_i$ and summing over $i$ with $d_i>0$ proves \eqref{noise}.

Each sample uses at most four value queries in a single batch. The
samples for $\widehat d$ and $\widehat g_0$ can be taken in parallel
since $x_0=\zero$. Each subsequent evaluation of $g$ uses one batch.
After the first batch the total number of queries is at most
\[
 4n\left(\left\lceil\frac{2^{18}}{\tau}\right\rceil+
       \sum_{j=0}^N\left\lceil\frac{2^{14}\sqrt{w_j}}{\tau}\right\rceil
      \right)=O(n/\epsilon),
\]
since $\sum_{j=0}^N\sqrt{w_j}\le1+(1-\sqrt\alpha)^{-1}$ and
$N=O(\log(2/\epsilon))$. Adding the $O(n\log(2n))$ queries of the
first batch proves the lemma.
\end{proof}

Combining Lemmas~\ref{lem:update} and~\ref{lem:sampling} completes
the proof of Theorem~\ref{thm:upper}.

\clearpage
\section{A directed cut on sign vectors}\label{sec:graph}

Fix an integer $m\ge3$. To prove Theorem~\ref{thm:lower}, we construct
a directed graph whose vertices have labels $x=(x_1,\ldots,x_m)\in\signs^m$.
We want a cut of large value that an algorithm cannot find in $m-2$ rounds.

\subhead{The cut and the idealized query problem}

Consider the set $S^*=\{x:x_m=+1\}$. We put weight only on arcs $(x,y)$
for which $y_m=-x_m$. Thus every arc has exactly one endpoint in $S^*$,
and the value of the directed cut is the total weight of the arcs
\emph{leaving} $S^*$. If the two orientations have equal weight, exactly
half the total weight leaves $S^*$. We give more weight to arcs from
$x_1=+1$ to $y_1=-1$ than to the reverse arcs. We will show that the
first and last signs are positively correlated, so this change increases
the value of $S^*$.

Let $H(z)$ be the expected value of the cut obtained by including each
vertex $x$ independently with probability $z_x$. To see why the last
sign is hard to learn, we first consider an idealized problem in which
a query specifies a fractional cut $z$, instead of a set, and returns
the entire gradient $\nabla H(z)$. We work with the copies of the vertices defined in
Section~\ref{sec:reveal}, which all have the same weighted degree.
Initially we know only the first sign of each
label. The query points and the output must assign the same probability
to copies that agree on all the signs revealed so far.

Suppose we know the first $j$ signs. To compute a marginal at a vertex,
we only need the distribution of the first $j$ signs of its neighbor.
We choose the weights so that this distribution depends on the vertex
through its first $j+1$ signs. Revealing one more sign of every label
therefore suffices to answer an entire batch of gradient queries.
After $m-2$ rounds we know only the first $m-1$ signs. We will prove
that every fractional cut using these signs has value strictly less than
half the value of $S^*$.

\heading{From gradient queries to set queries.}
In the value oracle model a query is a set $S$ of elements and the
answer is the single number $f(S)$. To relate the two problems, we
replace each copy by a random block of $r$ elements. A set $S$ then
specifies the fractional cut $z(S)$ whose entry at each copy is the
fraction of its block contained in $S$. Consider first the function
$f(S)=H(z(S))$. There are two differences from the idealized problem.
The answers are values instead of gradients, and the points $z(S)$ need
not assign the same probability to copies that agree on all the signs
revealed so far.

The first difference affects the number of queries but not the number of
rounds. Since there are no self-loops, $H$ is linear in each coordinate.
Thus if $e\notin S$ belongs to the block of copy $i$, then
\[
 f(S\cup\{e\})-f(S)=\frac1r\,\partial_iH(z(S)),
\]
and the same holds for $f(S)-f(S\setminus\{e\})$ if $e\in S$. One round
of set queries, consisting of $S$ and the $n$ sets that differ from $S$ in
one element, therefore gives every entry of $\nabla H(z(S))$. Conversely,
$H$ is quadratic and $H(\zero)=0$, so
\[
 H(z)=\tfrac12\,z\tran\big(\nabla H(\zero)+\nabla H(z)\big),
\]
and gradient queries at $\zero$ and $z$ in the same round give the
value $H(z)$.

The second difference is the main difficulty. Suppose we choose $S$
knowing only the first $j$ signs of the label of each element. Since the
blocks are random, we cannot distinguish elements whose labels agree on
these signs. With high probability, $S$ contains nearly equal fractions of
any two blocks whose labels agree on them. Thus $z(S)$ is close to a query
point allowed in the idealized problem, but usually not equal to it. Because the
answers are exact, even a small deviation can reveal the remaining signs.
In fact, a cut function is determined by its values on the sets of at
most two elements. For $f(S)=H(z(S))$, a single round of $O(n^2)$ queries
would therefore determine $f$ completely, even though $z(S)$ is close to
$\zero$ for all these sets when the blocks are large.

To hide the effect of these deviations, Section~\ref{sec:smooth} replaces
$H$ by a function that differs from it by only a small fraction of the
gap between the two types of cuts. If $z$ is sufficiently close to a
query point allowed when we know the first $j$ signs, the new function
has the same value at $z$ and at the point obtained by averaging $z$ over
the copies that agree on the first $j+1$ signs. As in the idealized
problem, one more sign of every label then suffices to answer the query.
Section~\ref{sec:oracle} shows that, with high probability, all the
queries and the output are sufficiently close to such points. We can
therefore answer the set queries exactly while revealing at most one
additional sign per round, and the value of the output is close to that of
a fractional cut using only the first $m-1$ signs.

\subhead{Choosing the weights}

Let $u=4$ and $t=8^{1-m}$. For $1\le i<m$, write
\[
 d_i(x)=\frac{x_i-x_{i+1}}2 .
\]
Thus $d_i(x)=0$ if the two signs agree and $d_i(x)=x_i$ otherwise.
We first define symmetric weights
\begin{equation}\label{law}
 W_{xy}=\one_{\{y_m=-x_m\}}(3+x_1y_1)
        \prod_{i=1}^{m-1}u^{d_i(x)d_i(y)} .
\end{equation}
The $i$th factor is $u$ if both labels change sign in the same direction,
$1/u$ if they change in opposite directions, and $1$ if at least one
label keeps its sign. The product over consecutive coordinates will
allow us to compute the distribution of a neighbor one sign at a time.

Let $Z=\sum_{x,y}W_{xy}$ and $A=W/Z$. We draw a random arc
$(\xx,\yy)$ with probability proportional to its symmetric weight,
$\Pr(\xx=x,\yy=y)=A_{xy}$, and call $\xx$ and $\yy$ its endpoints. Each factor in
\eqref{law} is symmetric in $x$ and $y$, so $W_{yx}=W_{xy}$.
Hence $\Pr(\xx=x,\yy=y)=\Pr(\xx=y,\yy=x)$ for all $x,y\in\signs^m$,
that is, $(\yy,\xx)$ has the same distribution as $(\xx,\yy)$. In this
sense the endpoints are exchangeable. Every pair of positive weight satisfies
$y_m=-x_m$, so $\yy_m=-\xx_m$ always.

Reversing all signs of both labels preserves $W$. Indeed,
$d_i(-x)=-d_i(x)$, so $W_{-x,-y}=W_{xy}$.
Hence $(-\xx,-\yy)$ has the same distribution as $(\xx,\yy)$, and for
every $i\in[m]$,
\[
 \Pr(\xx_i=1)=\Pr(-\xx_i=1)=\Pr(\xx_i=-1)=\tfrac12 .
\]
By exchangeability the same holds for $\yy_i$, so each sign of each
endpoint is uniform on $\signs$. In particular, $\E\xx_i=\E\yy_i=0$.

We now give the arc $(x,y)$ weight $G_{xy}=(1+t(x_1-y_1))A_{xy}$.
These weights are nonnegative since $2t<1$, and they sum to
$1+t\E[\xx_1-\yy_1]=1$. As there are no self-loops, the expected value of
a fractional cut $z\in[0,1]^{\signs^m}$ is
\begin{equation}\label{directed}
 H(z)=z\tran G(\one-z)
     =\E\big[(1+t(\xx_1-\yy_1))z_{\xx}(1-z_{\yy})\big].
\end{equation}
The sum of the weights of the two orientations of an edge is unchanged.
In matrix form, $G+G\tran=2A$. Consequently,
\[
 z\tran Gz=\tfrac12 z\tran(G+G\tran)z=z\tran Az,\qquad
 H(z)=z\tran G\one-z\tran Az .
\]
Thus the change in orientation affects only the linear term of $H$.
To quantify its effect on the cut $S^*$, we bound the correlation
between the first and last signs under the symmetric distribution $A$.

\begin{lemma}[Correlation of the first and last signs]\label{lem:corr}
Let $s_*=\E[\xx_1\xx_m]$. For the weights in \eqref{law},
\[
 Zs_*=4(3/4)^{m-1},\qquad Z\le4\cdot6^{m-1},\qquad
 s_*\ge 8^{1-m}=t .
\]
\end{lemma}

\begin{proof}
We first compute the numerator $Zs_*$. By exchangeability,
$\E[\yy_1\xx_m]=\E[\xx_1\yy_m]=-\E[\xx_1\xx_m]$. It follows that
\begin{equation}\label{numerator}
 Zs_*=\sum_{x,y}W_{xy}\,\frac{x_1-y_1}{2}\,x_m .
\end{equation}
We claim that only the pairs with $y=-x$ contribute to the sum.
Pairs with $x_1=y_1$ have zero contribution. For any remaining pair
of positive weight that agrees in some coordinate, let $k$ be the
first such coordinate. Since $x_m\ne y_m$, we have $2\le k<m$.
Exchange the first $k$ coordinates of the two labels to obtain
\[
 \begin{aligned}
 x'&=(y_1,\ldots,y_k,x_{k+1},\ldots,x_m),\\
 y'&=(x_1,\ldots,x_k,y_{k+1},\ldots,y_m).
 \end{aligned}
\]
For $i<k$, this exchanges $d_i(x)$ and $d_i(y)$. For $i=k$ both
differences stay the same since $x_k=y_k$, and for $i>k$ we have
changed neither label at the relevant coordinates. Also
$x'_1y'_1=x_1y_1$, so $W_{x'y'}=W_{xy}$. The first agreement is still
at $k$, and a second exchange restores the original pair. Since
$x'_1-y'_1=-(x_1-y_1)$ and $x'_m=x_m$, the two terms in
\eqref{numerator} cancel.

For $y=-x$, let $T\subseteq[m-1]$ be the set of indices at which $x$
changes sign. Then $d_i(y)=-d_i(x)$, and hence
\[
 W_{x,-x}=2u^{-|T|},\qquad
 \frac{x_1-y_1}{2}\,x_m=x_1x_m=(-1)^{|T|}.
\]
For each $T$ either choice of $x_1$ determines the entire label. Summing
over these choices and then over $T$ gives
\begin{equation}\label{correlation-sum}
 Zs_*=4\sum_{T\subseteq[m-1]}(-1/u)^{|T|}
     =4\sum_{k=0}^{m-1}\binom{m-1}{k}(-1/u)^k
     =4(1-1/u)^{m-1}.
\end{equation}

\newpage
We next bound $Z$ by summing over the pairs $(x_i,y_i)$ in order.
To include the factor $3+x_1y_1$ in this calculation, let
$a_i=3+x_i y_i$. Whenever $W_{xy}>0$, we have $a_m=2$ and
\[
 W_{xy}=a_m\prod_{i=1}^{m-1}
          \frac{a_i}{a_{i+1}}u^{d_i(x)d_i(y)} .
\]
For a fixed pair $(x_{i+1},y_{i+1})$, the table gives the four possible
values of the $i$th factor. By simultaneous sign reversal it suffices
to consider the two columns shown, where $+$ and $-$ denote $1$ and $-1$.
\[
 \begin{array}{c|cc}
  &\multicolumn{2}{c}{(x_{i+1},y_{i+1})}\\
 (x_i,y_i)&(+,+)&(+,-)\\ \hline
 (+,+)&1&2\\
 (-,-)&u&2\\
 (+,-)&1/2&1\\
 (-,+)&1/2&1/u\\ \hline
 \text{sum}&2+u&5+1/u
 \end{array}
\]
For example, if the next pair is $(+,-)$, either equal pair gives
$a_i/a_{i+1}=2$ and only one sign changes. The pair $(-,+)$ gives
$a_i/a_{i+1}=1$ and both signs change in opposite directions.

Since $u=4$, the column sums are $6$ and $21/4$. Thus summing over
$(x_1,y_1)$ contributes a factor of at most $6$ for every fixed
$(x_2,y_2)$. Repeating the bound for the first $m-1$ pairs leaves
two possible final pairs, each with $a_m=2$. Using
\eqref{correlation-sum}, we conclude that
\[
 Z\le4\cdot6^{m-1},\qquad
 s_*=\frac{4(3/4)^{m-1}}{Z}
 \ge\left(\frac{3/4}{6}\right)^{m-1}=8^{1-m}.
\]
\end{proof}

\section{Comparing cuts with and without the last coordinate}\label{sec:cuts}

Let $z^*$ be the indicator vector of $S^*$, so $z_x^*=(1+x_m)/2$.
We compare $z^*$ with a fractional cut $z$ that assigns the same
probability to the two labels $(a,+1)$ and $(a,-1)$ for every
$a\in\signs^{m-1}$. Such a cut can use all the information available
after $m-2$ rounds in the idealized problem.

The constant fractional cut $z=\one/2$ has value $1/4$. To prove a
lower bound we need to show that using the first $m-1$ signs improves
this value by less than half the improvement of $H(z^*)$ over $1/2$.

\begin{lemma}[Value of a cut that omits the last sign]\label{lem:cuts}
For every $z\in[0,1]^{\signs^m}$ depending only on the first $m-1$
coordinates,
\[
 H(z^*)\ge h_*:=\frac12+t^2,\qquad
 H(z)\le h_0:=\frac14+\frac{t^2}3 .
\]
In particular,
\[
 \frac12H(z^*)-H(z)\ge\gamma:=\frac{h_*}2-h_0=\frac{t^2}6 .
\]
\end{lemma}

\begin{proof}
Since $\yy_m=-\xx_m$, we have $z_{\xx}^*(1-z_{\yy}^*)=z_{\xx}^*$.
Using \eqref{directed}, the symmetry of the signs and
Lemma~\ref{lem:corr}, we obtain
\begin{equation}\label{hidden}
 \begin{aligned}
 H(z^*)&=\frac12\E\big[(1+t(\xx_1-\yy_1))(1+\xx_m)\big]\\
       &=\frac12+\frac t2\E[(\xx_1-\yy_1)\xx_m]\\
       &=\frac12+t s_*\ge\frac12+t^2 .
 \end{aligned}
\end{equation}

Now let $\mathsf a,\mathsf b$ be the first $m-1$ coordinates of
$\xx,\yy$, respectively. Write $z_{(a,\zeta)}=1/2+v_a$ for either
choice of the last sign $\zeta$. Expanding \eqref{directed} gives
\begin{align*}
 \E[z_{\xx}(1-z_{\yy})]
 &=\frac14+\frac12\E[v_{\mathsf a}-v_{\mathsf b}]
                  -\E[v_{\mathsf a}v_{\mathsf b}]
   =\frac14-\E[v_{\mathsf a}v_{\mathsf b}],\\
 \E[(\xx_1-\yy_1)z_{\xx}(1-z_{\yy})]
 &=\E[(\xx_1-\yy_1)z_{\xx}]
   =\E[(\xx_1-\yy_1)v_{\mathsf a}].
\end{align*}
The first equality on the second line uses exchangeability of $\xx$ and $\yy$, since
$(\xx_1-\yy_1)z_{\xx}z_{\yy}$ changes sign when we swap $\xx$ and $\yy$.
It follows that
\begin{equation}\label{cut-expansion}
 H(z)=\frac14-Q+tB,\qquad
 Q=\E[v_{\mathsf a}v_{\mathsf b}],\qquad
 B=\E[(\xx_1-\yy_1)v_{\mathsf a}].
\end{equation}
Here $tB$ is the value that $z$ gains from the orientation bias
$t(\xx_1-\yy_1)$ in the arc weights, which favors arcs from first sign
$+1$ to first sign $-1$. It is linear in $v$. The term $Q$ is the value
that $z$ loses on the symmetric weights $A$ by deviating from the
constant cut $\one/2$. It is quadratic in $v$. We will show that
$B^2\le 4Q/3$, so the net gain $tB-Q$ is at most $t^2/3$.

\heading{The joint distribution of the first $m-1$ signs.}
Let $\Pi_{ab}=\Pr(\mathsf a=a,\mathsf b=b)$. Summing over the two
possible last signs gives
\[
 \Pi_{ab}=\frac1Z\sum_{\zeta\in\signs}W_{(a,\zeta),(b,-\zeta)} .
\]
Only the last factor in the product in \eqref{law} depends on $\zeta$.
If $a_{m-1}=b_{m-1}$, exactly one sign changes in the last step, so
the sum of this factor over $\zeta$ is $2$. If $a_{m-1}=-b_{m-1}$,
one choice of $\zeta$ changes neither sign and the other changes both
in opposite directions. The sum is then $1+1/u$. Thus, setting
\[
 \Lambda=\begin{pmatrix}2&1+1/u\\1+1/u&2\end{pmatrix},\qquad
 R_{ab}=\frac3Z\Lambda_{a_{m-1},b_{m-1}}
              \prod_{i=1}^{m-2}u^{d_i(a)d_i(b)},
\]
we have
\begin{equation}\label{joint-signs}
 \Pi_{ab}=\left(1+\frac{a_1b_1}{3}\right)R_{ab}.
\end{equation}

We claim that $R$ is positive semidefinite. The eigenvalues of $\Lambda$
are $3+1/u$ and $1-1/u$, both positive since $u>1$. The matrix
$\widetilde\Lambda$ with entries
$\widetilde\Lambda_{ab}=\Lambda_{a_{m-1},b_{m-1}}$ repeats the rows and
columns of $\Lambda$. For every $x\in\R^{\signs^{m-1}}$, setting
$y_\sigma=\sum_{a:\,a_{m-1}=\sigma}x_a$ for $\sigma\in\signs$, we get
$x\tran\widetilde\Lambda x
 =\sum_{a,b}x_a\Lambda_{a_{m-1},b_{m-1}}x_b
 =y\tran\Lambda y\ge0$,
so $\widetilde\Lambda$ is positive semidefinite as well. For each
$i\le m-2$, let $(q_k)_a=d_i(a)^k$ for $k\ge1$ and $q_0=\one$. Then
\[
 \big[u^{d_i(a)d_i(b)}\big]_{a,b}
 =\sum_{k\ge0}\frac{(\log u)^k}{k!}q_kq_k\tran .
\]
Each partial sum is positive semidefinite, and hence so is its limit.

Write $U^{(i)}=\big[u^{d_i(a)d_i(b)}\big]_{a,b}$ and let $\circ$ denote
the entrywise product, $(M\circ N)_{ab}=M_{ab}N_{ab}$. Then
\[
 R=\frac3Z\,\widetilde\Lambda\circ U^{(1)}\circ\cdots\circ U^{(m-2)},
\]
and we have just shown that each factor is positive semidefinite.
Every positive semidefinite matrix $M$ is a Gram matrix:
$M_{ab}=\ip{g_a}{g_b}$, where $g_a$ is the $a$th row of $M^{1/2}$.
Let $g^{(0)}_a$ and $g^{(i)}_a$ be such vectors for $\widetilde\Lambda$ and
$U^{(i)}$, respectively. Since
$\ip{g\otimes h}{g'\otimes h'}=\ip{g}{g'}\ip{h}{h'}$, the vectors
$r_a=g^{(0)}_a\otimes g^{(1)}_a\otimes\cdots\otimes g^{(m-2)}_a$
satisfy
\[
 R_{ab}=\frac3Z\prod_{i=0}^{m-2}\ip{g^{(i)}_a}{g^{(i)}_b}
       =\frac3Z\ip{r_a}{r_b},
\]
which proves the claim that $R$ is positive semidefinite.

\heading{Bounding the gain from the orientation bias.}
Let $e_a=a_1$ and $E=\diag(e)$. By \eqref{joint-signs},
$\Pi=R+ERE/3$. Since the entries of $\Pi$ sum to one, we obtain
\begin{align*}
 1&=\one\tran\Pi\one=\one\tran R\one+\tfrac13 e\tran Re,\\
 Q&=v\tran\Pi v=v\tran Rv+\tfrac13(Ev)\tran R(Ev).
\end{align*}
Also, $(a_1-b_1)(1+a_1b_1/3)=2(a_1-b_1)/3$, since $a_1^2=b_1^2=1$.
Consequently,
\begin{align*}
 B&=\sum_{a,b}\Pi_{ab}(a_1-b_1)v_a
   =\frac23\sum_{a,b}R_{ab}(a_1-b_1)v_a\\
  &=\frac23\big((Ev)\tran R\one-v\tran Re\big).
\end{align*}
Applying Cauchy--Schwarz to the vectors $(v,Ev/\sqrt3)$ and
$(-e,\sqrt3\,\one)$ with the positive semidefinite matrix
$\diag(R,R)$ gives
\[
 B^2\le\frac49
 \underbrace{\big(v\tran Rv+\tfrac13(Ev)\tran R(Ev)\big)}_{Q}
 \underbrace{\big(e\tran Re+3\one\tran R\one\big)}_{3}
 =\frac43 Q .
\]
Substituting in \eqref{cut-expansion} and completing the square gives
\begin{equation}\label{vis}
 H(z)\le\frac14-Q+2t\sqrt{Q/3}
      =\frac14+\frac{t^2}3-\left(\sqrt Q-\frac t{\sqrt3}\right)^2
      \le h_0 .
\end{equation}
Combining \eqref{hidden} and \eqref{vis} proves the lemma.
\end{proof}

\section{What a gradient query reveals}\label{sec:reveal}

We now show that, in the idealized query problem of
Section~\ref{sec:graph}, one round of queries exposes at most one
additional sign of each label. Suppose the query points assign the same
probability to vertices that agree on the first $j$ signs. Then the
answers are determined by the first $j+1$ signs of every label, so
they can be computed without knowing the remaining signs.
The marginal at a vertex depends both on the total weight of the arcs
incident to that vertex and on the conditional distribution of its
neighbors. We split each vertex into copies of equal weighted degree,
that is, with the same total weight of incident arcs under the
symmetric weights $A$. Then only the conditional distribution of the
neighbors remains to be analyzed.

\subhead{Splitting vertices into copies of equal weighted degree}

We replace each vertex $x$ by a number of copies proportional to its
weighted degree $\Pr(\xx=x)=\sum_yA_{xy}$. Since $u=4$, the
factor $4u^{d_i(x)d_i(y)}$ takes values in $\{1,4,16\}$. It follows
from \eqref{law} that $4^{m-1}W_{xy}$ is an integer. Let
\begin{equation}\label{copies}
 k_x=4^{m-1}\sum_y W_{xy},\qquad
 K=\sum_x k_x=4^{m-1}Z\le4\cdot24^{m-1},
\end{equation}
where the inequality follows from Lemma~\ref{lem:corr}. Each $k_x$ is
positive since $W_{x,-x}>0$, and $K=\exp(O(m))$.

Make $k_x$ copies of every $x$ and index all copies by $[K]$. Given
the random arc $(\xx,\yy)$, choose a copy $I$ of $\xx$ and a copy $J$
of $\yy$ independently and uniformly among their respective copies.
If $i$ is a copy of $x$ and $k$ is a copy of $y$, then
\[
 \Pr(I=i)=\frac{\Pr(\xx=x)}{k_x}
         =\frac{\sum_y W_{xy}}{Zk_x}=\frac1K,\qquad
 B_{ik}:=\Pr(I=i,J=k)=\frac{A_{xy}}{k_x k_y}.
\]
Thus $B$ is symmetric and every row and column sums to $1/K$, that is,
all copies have the same weighted degree. We use
the same notation $H$ for the cut function on the copies, defined by
\[
 H(z)=\E\big[(1+t(\xx_1-\yy_1))z_I(1-z_J)\big],
 \qquad z\in[0,1]^K .
\]
Whenever all copies of each vertex have the same inclusion probability,
this expression agrees with \eqref{directed}.

For $0\le j\le m-2$, partition the copies into groups according to
the first $j+1$ signs of their labels. Let $P_j$ replace each entry
of $z$ by the average over its group. Equivalently, if $i$ belongs to
a group $U$, then
\[
 (P_jz)_i=\frac1{|U|}\sum_{k\in U}z_k .
\]
Thus $P_0$ averages over copies with the same first sign, and $P_{m-2}$
averages over copies that agree on the first $m-1$ signs. At level
$m-1$ we put each copy in a separate group, so $P_{m-1}$ is the
identity. These partitions are nested. Averaging over a finer partition
preserves the mean of every coarser group, and hence
\begin{equation}\label{nested-averages}
 P_j\tran=P_j,\qquad P_iP_j=P_{\min(i,j)} .
\end{equation}

\begin{lemma}[Dependence on one additional sign]\label{lem:gradient}
For every $1\le j\le m-2$ and every $z\in[0,1]^K$,
\begin{equation}\label{one}
 z=P_{j-1}z\quad\Longrightarrow\quad
 \nabla H(z)=P_j\nabla H(z).
\end{equation}
Furthermore, the Hessian of $H$ is the constant matrix
$\nabla^2 H=-2B$. In particular, every entry of $\nabla^2 H$ is
nonpositive and $\|\nabla^2 H\|_{\op}\le2/K$.
\end{lemma}

\begin{proof}
Let $a_i=\E[1+t(\xx_1-\yy_1)\mid I=i]$. The term
$\E[(\xx_1-\yy_1)z_Iz_J]$ vanishes because swapping $(\xx,I)$ with
$(\yy,J)$ preserves the joint distribution but flips the sign of
$(\xx_1-\yy_1)z_Iz_J$. Since $I$ is uniform and $B$ is symmetric,
\[
 H(z)=\frac1K a\tran z-z\tran Bz,\qquad
 \nabla H(z)=\frac1K a-2Bz,\qquad \nabla^2 H=-2B .
\]
The Hessian is entrywise nonpositive. To bound its operator norm,
use the row and column sums of $B$ to obtain, for every $v\in\R^K$,
\[
 |v\tran Bv|\le\sum_{i,k}B_{ik}|v_i v_k|
 \le\frac12\sum_{i,k}B_{ik}(v_i^2+v_k^2)=\frac1K\|v\|_2^2 .
\]
This proves the asserted Hessian bound.

To prove \eqref{one}, observe that $KB_{ik}=\Pr(J=k\mid I=i)$. The
$i$th entry of the gradient therefore satisfies
\begin{equation}\label{partial}
 K\partial_i H(z)
 =1+t\E[\xx_1-\yy_1\mid I=i]-2\E[z_J\mid I=i].
\end{equation}
If $i$ is a copy of $x$, conditioning on $I=i$ fixes $\xx=x$ and
gives no further information about $\yy$. When $P_{j-1}z=z$, the
value of $z_J$ depends only on the first $j$ signs of $\yy$. Thus it
suffices to show that the conditional distribution of these signs
depends on $x$ only through $x_1,\ldots,x_{j+1}$.

Fix $\xx=x$. Then $y_m=-x_m$. To find the conditional distribution of
the other signs, we collect the coefficients of $y_i$ in the exponent
of $u$ in \eqref{law}. With $d_0(x)=0$ and
$\lambda_i(x)=(d_i(x)-d_{i-1}(x))/2$, we have
\begin{align*}
 \sum_{i=1}^{m-1}d_i(x)d_i(y)
 &=\frac12\sum_{i=1}^{m-1}d_i(x)(y_i-y_{i+1})\\
 &=\sum_{i=1}^{m-1}\lambda_i(x)y_i-\frac12 d_{m-1}(x)y_m .
\end{align*}
The last term is fixed given $x$. For $\sigma\in\signs$, let
\[
 q_1(\sigma)=(3+x_1\sigma)u^{\lambda_1(x)\sigma},\qquad
 q_i(\sigma)=u^{\lambda_i(x)\sigma}\quad(2\le i<m).
\]
The conditional probability of $y$ is proportional to
$\prod_{i=1}^{m-1}q_i(y_i)$. Summing this product over the first
$m-1$ signs gives $\prod_{i=1}^{m-1}(q_i(1)+q_i(-1))$. Thus the
signs are conditionally independent, and for $b\in\signs^j$,
\[
 \Pr\big((\yy_1,\ldots,\yy_j)=b\mid\xx=x\big)
 =\prod_{i=1}^j\frac{q_i(b_i)}{q_i(1)+q_i(-1)} .
\]
For $i\le j$, the differences $d_i(x)$ and $d_{i-1}(x)$ involve
only the first $j+1$ signs of $x$. The same is therefore true of
both conditional expectations in \eqref{partial}. This proves
\eqref{one}.
\end{proof}

Every query in round $j$ of the idealized problem satisfies
$z=P_{j-1}z$, that is, it assigns the same probability to copies that
agree on the first $j$ signs. By Lemma~\ref{lem:gradient}, the answers
to the entire batch are then determined by the first $j+1$ signs of
every label. Thus round $j$ exposes at most one additional sign of each
label, namely the $(j+1)$st.
After $m-2$ rounds the output satisfies $z=P_{m-2}z$, so
Lemma~\ref{lem:cuts} gives $H(z)\le h_0$. We next show how to retain
this restriction when the query points are only approximately constant
on each group.

\section{Making small differences invisible to exact queries}\label{sec:smooth}

In Section~\ref{sec:reveal} we showed that if $z=P_{k-1}z$, the first
$k+1$ signs of each label suffice to determine the corresponding entry
of $\nabla H(z)$. In the construction of Section~\ref{sec:oracle}, a
query in round $k$ gives a vector $z$ that is typically close to
$P_{k-1}z$. Even a small difference between $H(z)$ and $H(P_kz)$ could
reveal information about the remaining signs, since the oracle returns
exact values. We therefore modify $H$ so that the two values agree
throughout a neighborhood of the points satisfying $z=P_{k-1}z$.

\begin{lemma}[Smooth approximation with exact agreement]\label{agreement}
Let $\eta=\gamma/16=t^2/96$. For a sufficiently large absolute constant
$C$, set
\[
 b=\frac{\eta}{10(m-2)},\qquad
 L=\left\lceil C(m-2)^3K/\eta\right\rceil,\qquad \rho=b\,2^{-L}.
\]
There exists a smooth nonnegative function $\obj$ on $[0,1]^K$ with
\[
 \obj(\zero)=\obj(\one)=0,\qquad
 \|\obj-H\|_\infty\le\eta,\qquad
 \partial_i\partial_h\obj(z)\le0\quad(1\le i,h\le K).
\]
For every $z\in[0,1]^K$ and $1\le k\le m-2$,
\begin{equation}\label{exact}
 \|z-P_{k-1}z\|_2\le\rho\quad\Longrightarrow\quad
 \obj(z)=\obj(P_kz).
\end{equation}
\end{lemma}

The uniform error bound $\|\obj-H\|_\infty$ preserves most of the gap between the two types
of cuts. The sign of the second derivatives $ \partial_i\partial_h\obj(z)\le0$ will imply submodularity of
the set function in Section~\ref{sec:oracle}. To satisfy both conditions,
we first bound the change in $H$ when we refine a partition by one level.

\subhead{The change in value between consecutive levels}

For $1\le i\le m-1$ let $H_i(z)=H(P_i z)$ and $Q_i=P_i-P_{i-1}$. Since
$P_{m-1}$ is the identity, we have
\[
 H=H_1+\sum_{j=1}^{m-2}\Delta_j,\qquad \Delta_j=H_{j+1}-H_j.
\]
By \eqref{nested-averages}, $Q_i^2=Q_i=Q_i\tran$ and $Q_iQ_h=0$ for
$i\ne h$. Thus the changes $Q_i z$ in the successive averages are
orthogonal. Write $b_j=\max_{j\le i\le m-1}\|Q_i z\|_2$.

\begin{lemma}[Taylor bounds for one change]\label{tay}
For every $z\in[0,1]^K$ and $1\le j\le m-2$,
\[
 |\Delta_j(z)|\le4b_j^2/K,\qquad
 \|\nabla\Delta_j(z)\|_2\le6b_j/K .
\]
\end{lemma}

\begin{proof}
Let $v=P_{j-1}z$ and $w=P_{j+1}z$. By \eqref{nested-averages},
$P_jv=P_jP_{j-1}z=P_{j-1}z=v$, and likewise $P_{j+1}v=v$. Hence
$H_j(v)=H_{j+1}(v)=H(v)$ and $\Delta_j(v)=0$. By the chain rule,
$\nabla H_i(v)=P_i\nabla H(P_iv)$. Applying \eqref{one} at $v$ gives
\[
 \nabla\Delta_j(v)=(P_{j+1}-P_j)\nabla H(v)
                 =(P_{j+1}-P_j)P_j\nabla H(v)=0 .
\]
This is where we use the dependence of the gradient on just one
additional coordinate.

By Lemma~\ref{lem:gradient}, $\nabla^2 H_i=-2P_iBP_i$ has operator norm
at most $2/K$, since $P_i$ is an orthogonal projection. Consequently
$\|\nabla^2\Delta_j\|_{\op}\le4/K$. Moreover, by orthogonality,
\[
 \|w-v\|_2^2=\|Q_jz+Q_{j+1}z\|_2^2
            =\|Q_jz\|_2^2+\|Q_{j+1}z\|_2^2\le2b_j^2.
\]
Since $P_iw=P_i z$ for $i=j,j+1$, both $\Delta_j$ and its gradient
take the same values at $z$ and $w$. Since $H$ is quadratic, so is
$\Delta_j$, and its Hessian is the constant matrix
$\nabla^2\Delta_j=-2(P_{j+1}BP_{j+1}-P_jBP_j)$. As $\Delta_j(v)=0$
and $\nabla\Delta_j(v)=0$, the second-order Taylor expansion about $v$
is exact:
\[
 \Delta_j(w)=\tfrac12(w-v)\tran\nabla^2\Delta_j\,(w-v),\qquad
 \nabla\Delta_j(w)=\nabla^2\Delta_j\,(w-v).
\]
Bounding the operator norm by $4/K$ and using the bound on $\|w-v\|_2$,
we obtain
\begin{align*}
 |\Delta_j(z)|&\le\tfrac12(4/K)\|w-v\|_2^2\le4b_j^2/K,\\
 \|\nabla\Delta_j(z)\|_2&\le(4/K)\|w-v\|_2\le4\sqrt2\,b_j/K\le6b_j/K .
\end{align*}
\end{proof}

\begin{proof}[Proof of Lemma~\ref{agreement}]
When $z$ is close to $P_{k-1}z$, we would like to omit the terms
$\Delta_j$ with $j\ge k$. The remaining sum is $H_k(z)=H(P_kz)$.
Lemma~\ref{tay} shows that we lose little in value by omitting
$\Delta_j$ whenever $b_j$ is small. We first do this smoothly at a
single scale $s$ and then average over scales to control the second
derivatives.

\heading{Approximation at scale $s$.}
Fix a smooth function $\chi:[0,\infty)\to[0,1]$ equal to one on $[0,1]$
and zero on $[4,\infty)$. For $s>0$ set
\[
 \nu_i(z)=\|Q_i z\|_2^2/s^2,\qquad
 c_{j,s}(z)=1-\prod_{i=j}^{m-1}\chi(\nu_i(z)),\qquad
 H^{(s)}=H_1+\sum_{j=1}^{m-2}c_{j,s}\Delta_j .
\]
If $b_j\le s$, all the factors in the product are one and $c_{j,s}=0$.
If $b_j\ge2s$, at least one factor vanishes and $c_{j,s}=1$. The
product lets us interpolate smoothly between these two cases without
differentiating the maximum $\nu_i(z)$ determining $b_j$.

Dropping the first factor can only increase the product. Hence
$1\ge c_{1,s}\ge\cdots\ge c_{m-2,s}\ge0$. Substituting the definition
of $\Delta_j$, we obtain the convex combination
\[
 H^{(s)}=(1-c_{1,s})H_1+
 \sum_{j=2}^{m-2}(c_{j-1,s}-c_{j,s})H_j+c_{m-2,s}H_{m-1}.
\]
In particular, $H^{(s)}$ is nonnegative and vanishes at $\zero$ and $\one$.
Whenever $c_{j,s}<1$, we have $b_j<2s$. Lemma~\ref{tay} therefore gives
\[
 |H^{(s)}(z)-H(z)|
 \le\sum_{j=1}^{m-2}(1-c_{j,s})|\Delta_j(z)|\le16(m-2)s^2/K .
\]

\heading{Bounding the second derivatives.}
Applying the product rule to each term $c_{j,s}\Delta_j$ in the
definition of $H^{(s)}$ gives
\[
 \nabla^2H^{(s)}
 =\Bigl(\nabla^2H_1+\sum_{j=1}^{m-2}c_{j,s}\nabla^2\Delta_j\Bigr)
  +\sum_{j=1}^{m-2}E_{j,s},
\]
where
\[
 E_{j,s}=(\nabla c_{j,s})(\nabla\Delta_j)\tran+
          (\nabla\Delta_j)(\nabla c_{j,s})\tran+\Delta_j\nabla^2 c_{j,s}
\]
collects the terms in which at least one derivative falls on the
coefficient $c_{j,s}$. The part in parentheses is the Hessian we would
get if the coefficients were constant. Regrouping it as in the convex
combination above, it equals
\[
 (1-c_{1,s})\nabla^2H_1+
 \sum_{j=2}^{m-2}(c_{j-1,s}-c_{j,s})\nabla^2H_j+c_{m-2,s}\nabla^2H_{m-1},
\]
a convex combination of the matrices $\nabla^2H_i=-2P_iBP_i$. Since
$B$ and every $P_i$ have nonnegative entries, all entries of this part
are nonpositive. Hence only the correction terms $E_{j,s}$ can make an
entry of $\nabla^2H^{(s)}$ positive, and it remains to bound their size.

Both derivatives of $c_{j,s}$ vanish for $b_j\le s$ and for $b_j\ge2s$,
including equality by smoothness. For $s<b_j<2s$, Lemma~\ref{tay} gives
$|\Delta_j|\le16s^2/K$ and $\|\nabla\Delta_j\|_2\le12s/K$.

To bound the derivatives of $c_{j,s}$, let $M_1=\sup|\chi'|$ and
$M_2=\sup|\chi''|$ be the largest absolute values of the first and
second derivatives of $\chi$. Both are finite since $\chi$ is smooth
and constant on $[4,\infty)$. Since $Q_i$ is an orthogonal projection,
$\nabla\nu_i=2Q_i z/s^2$ and $\nabla^2\nu_i=2Q_i/s^2$. The derivatives of
$\chi$ at $\nu_i(z)$ vanish when $\|Q_i z\|_2>2s$. Thus
\begin{align*}
 \|\nabla(\chi\circ\nu_i)\|_2&\le4M_1/s,\\
 \|\nabla^2(\chi\circ\nu_i)\|_{\op}
 &\le M_2(4/s)^2+2M_1/s^2=(16M_2+2M_1)/s^2.
\end{align*}
The product defining $c_{j,s}$ has $m-j$ factors, each bounded by
one. The two derivatives can act on the same factor in $m-j$ ways and
on distinct factors in $(m-j)(m-j-1)$ ways. Consequently,
\[
 \|\nabla c_{j,s}\|_2\le\frac{4(m-j)M_1}{s},\qquad
 \|\nabla^2c_{j,s}\|_{\op}\le
 \frac{(m-j)(16M_2+2M_1)+16(m-j)(m-j-1)M_1^2}{s^2}.
\]
The powers of $s$ in the bounds for $\Delta_j$ and its gradient cancel
the inverse powers of $s$ in these two estimates. Since
$m-j\le m-1\le2(m-2)$, for an absolute constant $C_0$ we get
\[
 \|E_{j,s}\|_{\op}
 \le 2\|\nabla c_{j,s}\|_2\frac{12s}{K}
       +\frac{16s^2}{K}\|\nabla^2c_{j,s}\|_{\op}
 \le\frac{C_0(m-2)^2}{K}.
\]

\heading{Averaging over scales.}
Decreasing $s$ reduces the error in value, but the bound on $E_{j,s}$
is independent of $s$. However, for fixed $z$ and $j$, the correction
term $E_{j,s}(z)$ is nonzero only if $s<b_j<2s$, since both
derivatives of $c_{j,s}$ vanish otherwise. Among the scales
$s_\ell=b2^{-\ell}$, $1\le\ell\le L$, the intervals $(s_\ell,2s_\ell)$
are disjoint, so $E_{j,s_\ell}(z)$ is nonzero for at most one $\ell$.
Since the operator norm bounds each entry in absolute value, every
Hessian entry of the average $L^{-1}\sum_\ell H^{(s_\ell)}$ is at most
\[
 \frac1L\sum_{j=1}^{m-2}\frac{C_0(m-2)^2}{K}
 =\frac{C_0(m-2)^3}{KL}\le\frac{\eta}{K^2},
\]
where we take $C\ge C_0$ in the definition of $L$.

We can now make every second derivative nonpositive by adding a function
of the mean $\mu=K^{-1}\sum_i z_i$, which all the projections preserve.
Set
\begin{equation}\label{smooth}
 \obj(z)=\frac1L\sum_{\ell=1}^L H^{(s_\ell)}(z)+\eta\mu(1-\mu).
\end{equation}
The Hessian of the added term is $-2\eta\one\one\tran/K^2$, so this
correction suffices even for the diagonal entries. The term is
nonnegative, vanishes at $\zero$ and $\one$, and is at most $\eta/4$.
Since $s_\ell\le b$, the bound on the error at a single scale gives
\[
 \|\obj-H\|_\infty\le\frac{16(m-2)b^2}{K}+\frac\eta4
 =\frac{16\eta^2}{100(m-2)K}+\frac\eta4\le\eta ,
\]
where we used $\eta\le1$, $m\ge3$ and $K\ge1$.

\heading{Exact agreement.}
Suppose $\|z-P_{k-1}z\|_2\le\rho$ and let $w=P_kz$. For $i\ge k$
we have $Q_iP_{k-1}=0$, whence
\[
 \|Q_i z\|_2=\|Q_i(z-P_{k-1}z)\|_2\le\rho=s_L\le s_\ell
 \qquad(1\le\ell\le L).
\]
By nesting, $Q_iw=Q_i z$ for $i\le k$ and $Q_iw=0$ for $i>k$.
Now compare the factors $\chi(\nu_i)$ in the product defining
$c_{j,s_\ell}$, where $\nu_i(y)=\|Q_iy\|_2^2/s_\ell^2$ at this scale.
For $i\ge k$, the bound above gives $\nu_i(z)\le1$, and also
$\nu_i(w)\le1$, since $Q_kw=Q_kz$ and $Q_iw=0$ for $i>k$. As $\chi=1$
on $[0,1]$, these factors equal one at both $z$ and $w$. For $i<k$,
$Q_iw=Q_iz$ gives $\nu_i(w)=\nu_i(z)$, so these factors also agree.
It follows that $c_{j,s_\ell}(w)=c_{j,s_\ell}(z)$ for every $j$. For
$j\ge k$ every factor has $i\ge k$, so $c_{j,s_\ell}(w)=c_{j,s_\ell}(z)=0$. For $j<k$, $P_{j+1}w=P_{j+1}z$ and $P_jw=P_jz$, so
$\Delta_j(w)=\Delta_j(z)$. Finally $P_1w=P_1z$ and $\one\tran w=\one\tran z$.
Every term in \eqref{smooth} therefore agrees at $z$ and $P_kz$, proving
\eqref{exact}.
\end{proof}

\section{From fractional cuts to exact value queries}\label{sec:oracle}

We replace each copy in Section~\ref{sec:reveal} by a random block of
elements. A query set specifies a fractional cut by the fraction of
each block it contains. If we choose the set knowing only the first
$k$ signs of each label, then with high probability these fractions are
close to their averages over copies that agree on the first $k$ signs.
By \eqref{exact}, the value of the query is then determined by the
first $k+1$ signs of every label, so it can be computed exactly without
knowing the remaining signs. Thus, with high probability, each round
again exposes at most one additional sign of each label.

\begin{lemma}[An instance for a fixed query budget]\label{lem:instance}
Let $n\ge K$, let $r=\lfloor n/K\rfloor$, and suppose that the query
budget $q$ satisfies
\begin{equation}\label{failure}
 \beta:=2K(q+1)\exp(-2r\rho^2/K)\le\eta/2 .
\end{equation}
For every randomized algorithm using at most $m-2$ rounds and $q$ value
queries, there is a nonnegative submodular function on $[n]$ with
$F(\zero)=F(\one)=0$ and $M>0$ for which the output $S$ satisfies
\[
 \E f(S)\le\bigl(\tfrac12-t^2/8\bigr)M,\qquad
 \frac{t^2}{8}=2^{3-6m}.
\]
\end{lemma}

\begin{proof}
Choose a uniformly random partition of the first $Kr$ elements into
labeled blocks $V_1,\ldots,V_K$ of size $r$, one for each copy.
For $S\subseteq[n]$, let
\[
 z_i(S)=\frac{|S\cap V_i|}{r},\qquad f(S)=\obj(z(S)),
\]
where $\obj$ is the function of Lemma~\ref{agreement}. The remaining
$n-Kr$ elements have zero marginal. For every partition, $f$ is
nonnegative and $F(\zero)=F(\one)=0$.

To verify submodularity, fix $S\subseteq T$ and $e\in V_i\setminus T$.
Adding $e$ increases coordinate $i$ by $1/r$. Since every second
partial derivative of $\obj$ is nonpositive, $\partial_i\obj$ is
nonincreasing in every coordinate, including $i$. Using $z(S)\le z(T)$
we obtain
\begin{align*}
 f(S\cup\{e\})-f(S)
 &=\int_0^{1/r}\partial_i\obj(z(S)+v\ee_i)\,dv\\
 &\ge\int_0^{1/r}\partial_i\obj(z(T)+v\ee_i)\,dv
 =f(T\cup\{e\})-f(T).
\end{align*}
The union of the blocks whose labels have last sign $+1$ realizes the
cut $z^*$ of Lemma~\ref{lem:cuts}. Since $H(z^*)\ge h_*$, $H\le1$ and
$\|\obj-H\|_\infty\le\eta$, every partition satisfies
\begin{equation}\label{optimum}
 h_*-\eta\le M\le1+\eta .
\end{equation}

\subhead{Simulating the value oracle}

For $0\le k\le m-2$, let $\mathcal P_k$ be the labeled partition
obtained by merging the blocks whose labels agree on the first $k+1$
signs. For a group $U$ of copies at level $k$ and any $i\in U$,
\[
 (P_kz(S))_i
 =\frac1{|U|}\sum_{h\in U}\frac{|S\cap V_h|}{r}
 =\frac{|S\cap(\bigcup_{h\in U}V_h)|}{|\bigcup_{h\in U}V_h|}.
\]
Thus $\mathcal P_k$ determines $P_kz(S)$ for any given $S$. It also
determines $\mathcal P_0,\ldots,\mathcal P_{k-1}$ by merging groups.

Fix the seed and give the algorithm $\mathcal P_0$ for free. In each
round $k=1,\ldots,m-2$ we proceed as follows.
\begin{enumerate}
\item Let the algorithm choose its entire batch of queries using the
preceding answers.
\item Reveal $\mathcal P_k$ to the simulator, which returns
$\obj(P_kz(S))$ for each query $S$ in the batch.
\end{enumerate}
We enforce the query and round bounds on every simulated transcript,
padding with empty rounds if necessary. By induction, conditional on
$\mathcal P_{k-1}$, all preceding answers and hence the entire batch in
round $k$ are fixed. Similarly, the simulated output is fixed conditional
on $\mathcal P_{m-2}$.

Consider a simulated query $S$ in round $k$. Conditional on
$\mathcal P_{k-1}$, each block $V_i$ is a uniformly random $r$-subset
of the part containing it. The fraction of this part in $S$ is
$(P_{k-1}z(S))_i$. Applying Hoeffding's inequality for sampling without
replacement to the indicators of membership in $S$ gives
\[
 \Pr\left(\left|z_i(S)-(P_{k-1}z(S))_i\right|>
          \frac{\rho}{\sqrt K}\ \middle|\ \mathcal P_{k-1}\right)
 \le 2\exp(-2r\rho^2/K).
\]
If all $K$ deviations are at most $\rho/\sqrt K$, then
$\|z(S)-P_{k-1}z(S)\|_2\le\rho$. Thus \eqref{exact} gives
\[
 f(S)=\obj(z(S))=\obj(P_kz(S)),
\]
which is precisely the answer returned by the simulator.

Let $q_k$ be the number of queries in the simulated batch in round $k$.
Conditional on $\mathcal P_{k-1}$, the probability that any of the
$Kq_k$ deviations exceeds $\rho/\sqrt K$ is at most
$2Kq_k\exp(-2r\rho^2/K)$.

We also test the simulated output $S$, even
if the algorithm never queried it. The test checks
that all $K$ deviations $|z_i(S)-(P_{m-2}z(S))_i|$ are at most
$\rho/\sqrt K$, where $(P_{m-2}z(S))_i$ is the average block fraction
over the copies whose labels agree with that of $i$ on the first $m-1$
signs. The averaged vector $P_{m-2}z(S)$ depends only on these signs,
which is what lets us bound the value of the output below. The
simulated output is fixed conditional on $\mathcal P_{m-2}$, so
Hoeffding's inequality as above, with $k-1=m-2$, gives the same bound
$2K\exp(-2r\rho^2/K)$ for this single set. Taking expectations and using $\sum_k q_k\le q$, we obtain
\[
 \Pr(\text{any test fails})
 \le 2K\left(1+\sum_{k=1}^{m-2}\E q_k\right)e^{-2r\rho^2/K}
 \le 2K(q+1)e^{-2r\rho^2/K}=\beta .
\]
The simulation lets us establish these bounds without conditioning on
the correctness of earlier answers. If every test passes, induction on
the rounds shows that the true and simulated executions with this seed
have identical queries, answers and outputs.

\subhead{Bounding the value of the output}

Let $z$ be the vector of block fractions of the simulated output.
The entries of $P_{m-2}z$ depend only on the first $m-1$ signs, so
\eqref{vis} gives $H(P_{m-2}z)\le h_0$. On success,
$\|z-P_{m-2}z\|_\infty\le\rho/\sqrt K\le\rho$. To compare the two cut
values, observe that for any $z,w\in[0,1]^K$ and any arc $(i,k)$,
\begin{align*}
 |z_i(1-z_k)-w_i(1-w_k)|
 &\le |z_i-w_i|(1-z_k)+w_i|z_k-w_k|\\
 &\le 2\|z-w\|_\infty .
\end{align*}
Since the directed weights sum to one, the same bound holds for
$|H(z)-H(w)|$. Consequently, on success the actual output $S$ satisfies
\[
 f(S)=\obj(z)\le H(z)+\eta\le H(P_{m-2}z)+2\rho+\eta
 \le h_0+2\rho+\eta .
\]
On failure we still have $f(S)\le M\le1+\eta\le2$ by \eqref{optimum}.

Averaging over the partition and the seed gives an expected value of at
most $h_0+2\rho+\eta+2\beta$. Hence there is a fixed partition for which
the expectation over the seed alone satisfies
\[
 \E f(S)\le h_0+2\rho+\eta+2\beta\le h_0+3\eta ,
\]
where $2\rho\le2b\le\eta$ and $2\beta\le\eta$ by \eqref{failure}.
For this partition, \eqref{optimum} gives $M\ge h_*-\eta>0$. Using
$\gamma=h_*/2-h_0=t^2/6$ and $\eta=\gamma/16$, we obtain
\[
 \frac M2-\E f(S)
 \ge\frac{h_*-\eta}{2}-(h_0+3\eta)
 =\gamma-\frac72\eta=\frac{25}{32}\gamma .
\]
Since $M\le1+\eta\le25/24$, dividing by $M$ gives
\[
 \frac12-\frac{\E f(S)}M
 \ge\frac{25}{32}\cdot\frac{24}{25}\gamma
 =\frac34\gamma=\frac{t^2}{8}.
\]
Since $t=8^{1-m}$, we have $t^2/8=8^{1-2m}=2^{3-6m}$.
\end{proof}

\subhead{The size of the ground set}

\begin{proof}[Proof of Theorem~\ref{thm:lower}]
It remains to verify \eqref{failure}. For fixed $m$, the parameters $K,\eta,\rho$ are constants. If
$q=\exp(o(n))$, then $r=\lfloor n/K\rfloor$ grows linearly in $n$,
so $\beta\to0$ and \eqref{failure} holds for all sufficiently large $n$.

Now suppose $q\le n^d$ for a fixed $d\ge1$. For $n\ge2K$, we have
$r\ge n/(2K)$ and hence
\[
 \beta\le4Kn^d\exp(-n\rho^2/K^2).
\]
It therefore suffices to show that
\[
 \frac{n\rho^2}{K^2}\ge\log(8Kn^d/\eta).
\]
Since $K\le4\cdot24^{m-1}$ by \eqref{copies} and $\eta=t^2/96$ with
$t=8^{1-m}$, both $\log K$ and $\log(1/\eta)$ are $O(m)$.
By the definitions in Lemma~\ref{agreement},
\[
 L=\exp(O(m)),\qquad
 \log(1/\rho)=L\log 2+\log(1/b)=\exp(O(m)).
\]
It follows that $K^2/\rho^2\le\exp(\exp(O(m)))$. Choosing $C_d$ large
enough, for every $n\ge\exp(\exp(C_d(m-1)))$ we have $n\ge2K$ and
\[
 \frac{n\rho^2}{K^2}\ge\sqrt n\ge\log(8Kn^d/\eta).
\]
Applying Lemma~\ref{lem:instance} now gives both claims of
Theorem~\ref{thm:lower}.
\end{proof}

\clearpage
\section{Consequences of the main theorems}

We compare the two theorems for algorithms that must satisfy a
fixed round bound on every run. We note that 
we can derive a version of the lemma below that guarantees a lower bound of
$\Omega_d\left(\min\left\{\frac{\log(1/\epsilon)}{\log\log(1/\epsilon)},
\frac{\log n}{\log\log n} \right\}\right)$. This guarantee is beyond the scope of this work.

\begin{lemma}[Worst-case round complexity]\label{lem:worst}
Suppose the number of queries is polynomial in $n$ and $1/\epsilon$.
For an expected approximation ratio of at least $1/2-\epsilon$, the
optimal worst-case round bound uniform over $n$ is
$\Theta(\log(1/\epsilon))$ as $\epsilon\downarrow0$.
If the number of queries is at most $n^d$ for a fixed $d\ge1$, then
the worst-case number of rounds on a ground set of size $n$ is at least
\[
 \Omega_d\bigl(\min\{\log(1/\epsilon),\log\log n\}\bigr)
\]
as both terms grow.
\end{lemma}

\begin{proof}
The upper bound follows from Theorem~\ref{thm:upper}. For the lower
bound, fix $\epsilon>0$ sufficiently small. The query bound is then
polynomial in $n$ and hence subexponential in $n$. By
Theorem~\ref{thm:lower}, we can rule out $m-2$ rounds whenever
\[
 2^{3-6m}>\epsilon
 \quad\Longleftrightarrow\quad
 m<\frac{\log_2(1/\epsilon)+3}{6}.
\]
Taking the largest integer $m$ satisfying this inequality gives the
claimed lower bound uniform over $n$.

For a fixed ground-set size, Theorem~\ref{thm:lower} also requires
$C_d(m-1)\le\log\log n$. Take $m$ to be the integer part of a sufficiently
small constant, depending only on $d$, times
$\min\{\log(1/\epsilon),\log\log n\}$. Both inequalities then hold,
and $m\ge3$ once the minimum is sufficiently large.
\end{proof}

\begin{lemma}[Half the optimum on a fixed ground set]\label{lem:half}
For every $n\ge1$ there is an algorithm using $O(n^2)$ queries, at most $15$ rounds in expectation and $O(\log(2n))$ rounds on every run, with
\[
 \E f(S)\ge\left(\tfrac12+\tfrac1{4n}\right)M .
\]
\end{lemma}
\begin{proof}
For $n=1$ query both sets directly. For $n\ge2$, choose one element $i$ uniformly. In parallel run Theorem~\ref{thm:upper} with $\epsilon=1/(4n)$ on both restrictions fixing $i$, using the same $J$ in both. Evaluate the two outputs in one more round and take the better. The branch agreeing with $O$ has optimum $M$. Write $L_i,U_i$ for its smallest and largest feasible sets. If $i\in O$ then $L_i=\{i\}$ and $U_i=[n]$. Otherwise $L_i=\varnothing$ and $U_i=[n]\setminus\{i\}$. For nonempty $O$ a telescoping sum of marginals gives
\[
 M-F(\zero)\le\sum_{i\in O}\big(f(\{i\})-F(\zero)\big),
 \qquad \sum_{i\in O} f(\{i\})\ge M .
\]
If $O=\varnothing$, then $f(L_i)=M$ for all $i$. In either case $\E f(L_i)\ge M/n$. Applying the same argument to the submodular function $S\mapsto f([n]\setminus S)$ with optimum $[n]\setminus O$ gives $\E f(U_i)\ge M/n$. Thus the selected set has expected value at least
\[
 \left(\tfrac12-\tfrac1{4n}\right)M+\tfrac14\E[f(L_i)+f(U_i)]
 \ge\left(\tfrac12+\tfrac1{4n}\right)M.
\]
The two runs use $O(n^2)$ queries and $O(\log(2n))$ worst-case rounds. Sharing $J$ makes the total expected round count at most $14+1=15$.
\end{proof}

\bibliographystyle{plain}
\bibliography{references}
\end{document}